\documentclass[prb,twocolumn,superscriptaddress,amsmath,amssymb,floatfix]{revtex4-2}
\usepackage{graphicx}
\usepackage{xcolor}
\usepackage{bm}
\usepackage[T1]{fontenc}
\usepackage{dcolumn}
\usepackage[colorlinks=true,linkcolor=blue!50!black,citecolor=blue!50!black,urlcolor=blue!50!black]{hyperref}

\newcommand{\Jp}{J'}
\newcommand{\Sv}{\mathbf{S}}
\newcommand{\Lv}{\mathbf{L}}
\newcommand{\ket}[1]{|#1\rangle}
\newcommand{\bra}[1]{\langle #1|}

\begin{document}

\title{Switchable one-way facilitation in a driven Shastry-Sutherland lattice}

\author{Fabio Salvati}
\affiliation{CPHT, CNRS, \'Ecole polytechnique, IP Paris, 91120 Palaiseau, France}

\begin{abstract}
Excitations in many-body systems can spread by facilitation, where one excitation enables the next. In most cases this works both ways. In the frustrated Shastry-Sutherland lattice spins pair into singlets, and a singlet is blind to a neighbor that couples equally to its two spins. This makes facilitation one-way: an excited pair can excite the pairs beside it, but not those beyond its ends. The rule is known, but it stays hidden, because a new excitation costs energy. Here we show theoretically that a periodic modulation of the couplings can supply this energy and turn the rule into real one-way facilitation. If the modulation is opposite on the two spins of a pair, the direction reverses. The same switch decides whether the drive can create excitations from nothing. As long as the two spins are coupled equally, it cannot, whatever its strength and frequency, and an empty lattice stays empty. Including dephasing and decay in an effective model, we find an absorbing-state phase transition between a regime where excitations die out and one where they survive. The reversed drive instead keeps creating excitations, and the transition is washed out. The lattice thus provides the direction, with no asymmetry added by hand, and the drive selects it everywhere at once, without control of individual bonds. This could be explored in artificial quantum platforms where the couplings can be chosen, such as fermionic atoms in optical tweezers.
\end{abstract}

\maketitle

\section{Introduction}

Facilitation, the rule that one excitation enables another, underlies the slow cooperative relaxation of kinetically constrained models of glasses~\cite{Ritort2003} and of strongly dephased Rydberg gases~\cite{Lesanovsky2013,Valado2016}. In driven open systems it also leads to avalanches~\cite{Helmrich2020} and to transitions into an absorbing state~\cite{Marcuzzi2016,Buchhold2017}, which the dynamics can reach but not leave. In most of these systems the constraint is symmetric: if site $A$ can excite site $B$, then $B$ can excite $A$. Directed constraints behave differently. In the East model~\cite{Jackle1991}, where a site can only be flipped if its neighbor on one given side is excited, relaxation becomes hierarchical, and the quantum version of the model shows localization in the ground state and slow coherent dynamics~\cite{vanHorssen2015,Pancotti2020}. Rydberg arrays with alternating atom spacings have been proposed to realize such a one-way rule~\cite{ValenciaTortora2024} and to transport an excitation in a direction that is set, and can be reversed, by the order of global laser detunings~\cite{Wang2025}. In both cases, however, the asymmetry is put in by hand, through the spacing of the atoms.

\begin{figure*}[t]
\includegraphics[width=\textwidth]{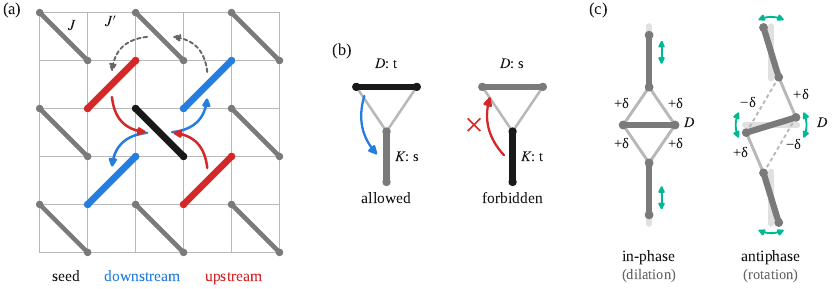}
\caption{The one-way rule and the switch. (a) Shastry-Sutherland lattice with dimers $J$ (thick) and interdimer bonds $J'$ (thin), in the equivalent square-lattice drawing. A single triplet, the seed (black), can excite its two downstream dimers (blue) and can be excited by its two upstream dimers (red); arrows give the direction of the in-phase facilitation. Dashed arrows close one of the shortest loops, a closed path of four dimers along the arrows. (b) One triangle with two equal bonds. The base dimer $D$ is on top. A triplet (t) on $D$ can flip its downstream neighbor $K$ (allowed, blue arrow); a triplet on $K$ cannot flip a singlet (s) on its upstream neighbor $D$, because $\Sv_D\ket{s}_D=0$ (forbidden, red arrow). (c) The two drives, for a dimer $D$ and the two dimers that touch its middle, at one instant. $\delta$ is the amplitude of the modulation on each bond. In-phase: both bonds of each triangle are modulated together, as under a dilation of the dimer pattern. Antiphase: the two bonds are modulated with opposite signs, as under rotations of the dimers. Green arrows show these motions.}
\label{fig:rule}
\end{figure*}

An alternative is to let the lattice itself provide the direction, through a selection rule. Frustrated magnets are natural candidates, since their geometry is known to constrain the dynamics~\cite{McClarty2020,Lee2021}. Here we consider the Shastry-Sutherland lattice, which consists of orthogonal spin-$1/2$ dimers [Fig.~\ref{fig:rule}(a)] with exchange $J$, coupled by an interdimer exchange $J'$~\cite{Shastry1981}. For $J'/J\lesssim0.675$ the product of dimer singlets is the exact ground state~\cite{Shastry1981,Corboz2013}, and the model describes $\mathrm{SrCu_2(BO_3)_2}$~\cite{Kageyama1999,Miyahara1999}, where Dzyaloshinskii-Moriya interactions together with a magnetic field also make the triplon bands topological, with chiral edge modes~\cite{Romhanyi2015}. The geometry of this lattice contains a one-way rule. Neighboring dimers meet in a T, where one end of a dimer touches the middle of the next and couples equally to both of its spins. This coupling vanishes when the dimer touched in the middle is a singlet, because a singlet has no total spin. An excited dimer, a triplet, can therefore excite the dimers beside it, but not those beyond its ends~\cite{Miyahara1999,Knetter2000}.

This rule is well known, but in the static magnet it stays hidden. Exciting a neighbor would create a second triplet, which costs the energy $J$, so it happens only virtually. Still, it has visible consequences, such as the near-immobility of single triplets~\cite{Miyahara1999}, the correlated hopping of triplet pairs~\cite{Momoi2000,Totsuka2001} and the faster decay of triplets when others are nearby~\cite{Zayed2014}.

These consequences, however, are all indirect. To our knowledge, it has not been explored whether the rule itself can be turned into real one-way facilitation, and whether its direction can then be switched. In this work we show that a periodic drive, which supplies the missing energy, can do both. Driven Shastry-Sutherland magnets have so far been studied through their optical response~\cite{Udono2024} and through phonons that modulate the magnetic interactions, break the frustration and excite singlet states~\cite{Giorgianni2023}. Here the goal is different: we modulate $J'$ so that a triplet excites its neighbors in a chosen direction. The drive frequency is close to the energy of one extra triplet, a form of resonant Floquet engineering~\cite{Eckardt2017}. If the two bonds of each T are modulated in phase, we find that the allowed excitation becomes real while the forbidden one stays forbidden. If they are modulated in antiphase, the direction reverses, because a singlet does respond to a difference between the two bonds. The lattice thus provides the direction, and the relative phase of the two bonds acts as a global switch.

The same phase also decides whether the drive can create triplets from nothing. In phase, with equal bonds, it cannot, whatever its amplitude and frequency, although driven interacting systems generically heat up~\cite{DAlessio2014,Lazarides2014}. We then show, in an effective model with dephasing and decay, that the switch carries over to the dissipative regime, where it sets the initial direction of avalanches and how well the state without triplets is protected. In phase, with equal bonds, this state is the absorbing state of a nonequilibrium phase transition, while in antiphase the drive itself creates triplets and the transition is washed out.

The paper is organized as follows. Section~\ref{sec:model} introduces the model, the two drives and the one-way rule. Section~\ref{sec:coherent} follows a single triplet under coherent driving and shows where the switch works. As a step closer to a real system, in Sec.~\ref{sec:open} we include dephasing and decay, and ask whether an avalanche started by one triplet survives, in which direction it spreads, and whether a lattice without triplets stays empty. Section~\ref{sec:outlook} summarizes the results and discusses possible realizations, and technical details are given in the Appendices.

\section{Model and protocol}\label{sec:model}

\subsection{Hamiltonian and drives}\label{sec:H}

Each T of the lattice consists of a base dimer $D$ and an apex dimer $K$, whose end spin $k$ sits next to the middle of $D$ [Fig.~\ref{fig:rule}(b)]. The spin $k$ and the two spins $D1$ and $D2$ of the base form a triangle. We write the two bonds of the triangle as $J'_{+}+J'_{-}$ (to $D1$) and $J'_{+}-J'_{-}$ (to $D2$), so that
\begin{align}
H(t) ={}& J\sum_{D}\Sv_{D1}\cdot\Sv_{D2} \nonumber\\
&+ \sum_{\langle k,D\rangle}\Big[J'_{+}(t)\,\Sv_k\cdot\Sv_D + J'_{-}(t)\,\Sv_k\cdot\Lv_D\Big],
\label{eq:H}
\end{align}
where $\Sv_D=\Sv_{D1}+\Sv_{D2}$ is the total spin of dimer $D$, $\Lv_D=\Sv_{D1}-\Sv_{D2}$ its spin difference, and the second sum runs over all triangles. We set $\hbar=1$. The static model has $J'_{+}=\Jp$ and $J'_{-}=0$. In what follows we consider two limiting drives [Fig.~\ref{fig:rule}(c)] with the same frequency $\omega$ and the same amplitude $\delta$ on each bond, both fixed in Sec.~\ref{sec:resonance},
\begin{align}
\text{in phase:}\quad & J'_{+}(t)=\Jp+\delta\cos\omega t,\quad J'_{-}=0, \nonumber\\
\text{antiphase:}\quad & J'_{+}=\Jp,\quad J'_{-}(t)=\sigma\,\delta\cos\omega t .
\label{eq:drive}
\end{align}
The two drives differ in the relative phase of the two bonds, which we call the drive phase. Under the in-phase drive both bonds of every triangle change together, as when all dimer centers move apart and back together, which keeps $k$ equally far from both spins of $D$. Under the antiphase drive they change with opposite signs, as when every dimer turns back and forth about its center by a small angle, which brings one spin of $D$ closer to $k$ and the other farther away. Both motions leave the length of each dimer, and hence $J$, unchanged. The sign $\sigma=\pm1$ says which of the two bonds gets stronger at a given instant. It can differ from triangle to triangle and is set by this motion. Unless stated otherwise all dimers turn the same way at each instant, all clockwise and then all counterclockwise, which we call the rotation pattern. In Appendix~\ref{app:patterns} we tested other patterns and obtained the same direction.

\subsection{The one-way rule and the dark state}\label{sec:rule}

A singlet has zero total spin, but its spin difference converts it into a triplet:
\begin{equation}
\Sv_D\ket{s}_D=0,\quad L^z_D\ket{s}_D=\ket{t_0}_D,\quad L^\pm_D\ket{s}_D=\mp\sqrt2\,\ket{t_\pm}_D .
\label{eq:rule}
\end{equation}
This is because the two behave differently when the two spins of the dimer are exchanged: the total spin stays the same, while the spin difference changes sign (Appendix~\ref{app:parts}).

In the static lattice, and under the in-phase drive, each T acts on its base only through the total spin. If the base is a singlet, nothing happens. A triplet can therefore excite (flip) the two dimers beside it, because there it is the base itself. It cannot excite the two dimers beyond its ends, because there the neighbor is the base, and it is a singlet~\cite{Miyahara1999}. We call the first two its downstream neighbors and the other two its upstream neighbors [blue and red in Fig.~\ref{fig:rule}(a)]. The direction is local, set by the axis of each dimer, and the lattice as a whole has no preferred direction.

Drawing an arrow from every dimer to its downstream neighbors gives a directed graph. It has closed paths, which we call loops. The shortest ones contain four dimers [dashed arrows in Fig.~\ref{fig:rule}(a)]. Facilitation can reach the upstream neighbors of a triplet only around a loop.

The one-way rule has a strong consequence. With equal bonds a triplet is needed to create another one, so if all dimers are singlets nothing happens. This all-singlet state, which we call the dark state, is an exact eigenstate of the static model for any $\Jp$~\cite{Shastry1981,McClarty2020}. It remains one under the in-phase drive, whatever its amplitude and frequency, because the two bonds of each T stay equal. This is unusual, since a driven interacting system generically absorbs energy and heats up~\cite{DAlessio2014,Lazarides2014}. The protection holds only for a lattice that starts empty: once there is a triplet, the drive can create more. It does not require a uniform drive or an isotropic exchange. It is enough that the two bonds of each T are equal, because all three components of $\Sv_D$ vanish on the singlet, and that the exchange inside each dimer treats its two spins alike.

The antiphase drive gives up this protection, and that is what lets it reverse the direction. It acts through the spin difference, which turns a singlet into a triplet [Eq.~\eqref{eq:rule}]. A triplet can now excite the dimers beyond its ends, and the arrows of the graph reverse. Beside the triplet, where the triplet itself is the base, the drive alone can no longer add another one, because the spin difference turns a triplet only into a singlet. The static coupling $\Jp$, however, is still present and still acts downstream, so the reversed direction is not protected by an exact rule.

Reversing the direction comes at a price, because the spin difference does more than this one step. It can also move a triplet to a neighboring dimer, and it can excite two neighboring singlets at once. Neither matches the drive, whose quantum is about $J$ (Sec.~\ref{sec:resonance}): moving a triplet costs almost nothing, and creating a pair costs about $2J$. Both are therefore weak, but they have two consequences. First, together with the static $\Jp$ they can leave a triplet downstream, which makes the reversed direction less clean (Sec.~\ref{sec:window} and Appendix~\ref{app:parts}). Second, the drive can now create pairs from nothing, so the all-singlet state is no longer dark. This matters once dissipation is included (Sec.~\ref{sec:seed}).

\subsection{Drive frequency and flip time}\label{sec:resonance}

The rule tells us which dimers a triplet can excite, but in the static lattice this happens only virtually, because the energy for the second triplet is missing. The drive can supply it if its frequency is right. We therefore need the frequency at which the step is resonant, and the time it takes. We start with the in-phase drive.

Consider a triplet, the seed, and one of its downstream neighbors. The drive conserves the total spin, which is 1 for the seed alone, so if the neighbor becomes a triplet the pair must have total spin 1 as well. The drive therefore connects only two states, with the neighbor a singlet or a triplet, through the matrix element $\delta/\sqrt2$. In the rotating-wave approximation only half of the drive amplitude is effective, so the coupling is
\begin{equation}
g = \frac{\delta}{2\sqrt2},
\label{eq:g}
\end{equation}
or $g\approx0.018J$ at $\delta=0.05J$. Because $g$ is small compared with $J$, the drive acts only when its frequency matches the energy difference between the two states.

The natural guess for this energy difference is $J$, the cost of one triplet. But the new triplet appears next to the seed, and the static coupling $\Jp$ makes neighboring triplets interact. To first order they behave as two spins $1$ with coupling $\Jp/2$. At total spin 1 this lowers the energy of the pair by $\Jp/2$~\cite{Knetter2000PRL}. The next term, $+\Jp^2/4J$, comes from virtual flips and follows from second-order perturbation theory (Appendix~\ref{app:freq}). Higher orders raise it slightly, and a fit to the numerical resonance over our range of $\Jp$ gives
\begin{equation}
\omega_f \simeq J - \Jp/2 + 0.28\,\Jp^2/J .
\label{eq:wf}
\end{equation}
At $\Jp=0.1J$ this is about $0.05J$ below $J$, almost three times $g$, so a drive at $\omega=J$ would miss the resonance.

At resonance the drive completes this step in the flip time $\tau=\pi/(2g)$, half a period of the Rabi oscillation between the two states. For a single neighbor and $\delta=0.05J$ this is $\tau=89/J$. On the lattice the seed drives two neighbors at once, and the maximum occupation can come earlier (Sec.~\ref{sec:effect}).

The antiphase drive works in the same way, with the upstream neighbors in place of the downstream ones. The coupling and the flip time are the same (Appendix~\ref{app:parts}). The resonance lies at $J-\Jp/2$, without a second-order term, and thus only about $\Jp^2/4J$ below $\omega_f$. We use $\omega_f$ for both drives, so that they differ only in the drive phase. This costs little (Appendix~\ref{app:freq}).

After the first step the drive should stop and not add a third triplet. This is possible because a third triplet joins a pair and not a single triplet, so it costs a different energy. The difference from $\omega_f$ is at least about $\Jp/2$. A drive whose coupling $g$ is small compared with this is therefore off resonance for the next step, and tends to stop after the first (Appendix~\ref{app:second}).

The drive cannot be too weak either, because it has to finish the first step before the two triplets move away. We use $\delta=0.05J$ in all main results, and Sec.~\ref{sec:window} shows for which $\Jp$ this choice meets both requirements. At $\Jp=0.1J$ each $\Jp$ bond then changes by up to half of its value, and for $\Jp<\delta$ the bonds change sign during part of each period. The one-way rule does not depend on this sign, but a platform whose exchange keeps one sign needs $\Jp\geq\delta$, which holds throughout the range found in Sec.~\ref{sec:window}.

\subsection{Observable}\label{sec:observable}

To measure the direction, we place one seed in the dark state and ask which of its neighbors the drive excites. The seed is a bare triplet, without virtual triplets around it (Appendix~\ref{app:space}). Let $n_x(t)$ be the triplet occupation per dimer, averaged over the two downstream ($x={\rm down}$) or the two upstream ($x={\rm up}$) neighbors of the seed. A small part of it, $n_x^{(0)}(t)$, is there even without the drive, because the static coupling $\Jp$ mixes virtual triplets into the neighbors, almost only downstream. We subtract it, add up what the drive contributes on each side, and compare the two sides through the contrast
\begin{equation}
C=\frac{I_{\rm down}-I_{\rm up}}{I_{\rm down}+I_{\rm up}},\qquad I_x=\int_0^{\tau}\big[n_x(t)-n_x^{(0)}(t)\big]\,dt .
\label{eq:C}
\end{equation}
$C=+1$ means that only the downstream side responds, and $C=-1$ that only the upstream side does. $C$ measures only the direction; the size of the response is given by the occupations themselves.

The integral also averages over the oscillations of the occupations at the drive frequency. We integrate up to the flip time $\tau$ of Sec.~\ref{sec:resonance}. This choice is a convention, so we also test windows from $\tau/2$ to $1.5\,\tau$. The window changes the size of $C$ but not its sign (Sec.~\ref{sec:window}).

\section{Coherent dynamics of one seed}\label{sec:coherent}

Section~\ref{sec:model} considered a single step, between a seed and one of its neighbors. On the lattice the seed has four neighbors, triplets can move, and loops connect the two sides. We now ask whether the drive still excites only the chosen side, and for which $\Jp$ and $\delta$.

\begin{figure}[t]
\includegraphics[width=\columnwidth]{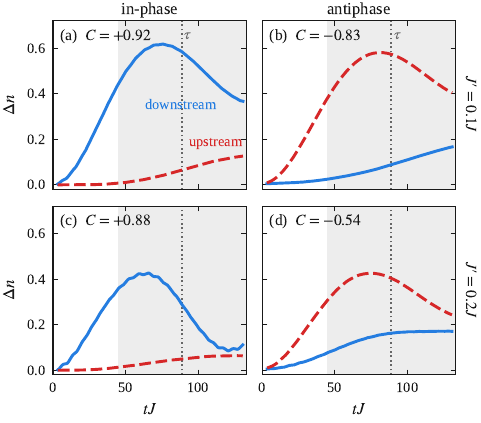}
\caption{One seed, two drive phases. Drive-induced triplet occupation per dimer, $\Delta n=n-n^{(0)}$, averaged over the two downstream (blue, solid) and over the two upstream (red, dashed) dimers of a seed triplet, for in-phase (left) and antiphase (rotation pattern, right) driving at $\omega_f$ with $\delta=0.05J$. Top row: $\Jp=0.1J$, inside the working range (Sec.~\ref{sec:window}). Bottom row: $\Jp=0.2J$, at its edge. Curves are averaged over one drive period to smooth the fast oscillations at $\omega_f$. Each panel gives the contrast $C$ of Eq.~\eqref{eq:C}. The dotted line marks $\tau=\pi/(2g)$, and the grey area the range of integration windows, from $\tau/2$ to $1.5\,\tau$. The dynamics is computed in a truncated space with up to six triplets on a 13-dimer disk around the seed (Appendix~\ref{app:space}).}
\label{fig:traces}
\end{figure}

\subsection{Facilitation and its reversal}\label{sec:effect}

Which neighbors of a seed does the drive excite? Figure~\ref{fig:traces} answers this at $\Jp=0.1J$, where the switch is cleanest (Sec.~\ref{sec:window}). We compute the dynamics in a truncated Hilbert space (Appendix~\ref{app:space}). Under in-phase driving the two downstream neighbors start to fill within two or three drive periods and reach a triplet occupation of about $0.6$ each. The seed drives both of them at once, so if they flipped independently each would reach $1$, and if only one of them could be excited at a time each would reach $0.5$. An occupation of $0.6$ therefore means that the drive adds slightly more than one complete triplet next to the seed. The upstream neighbors stay below $0.07$ up to $\tau$ and pick up about $0.13$ by $1.5\,\tau$. The rule forbids the seed to act on them, so they can only be reached along longer paths of the directed graph, such as its four-dimer loops, and the small signal they pick up comes late. Antiphase driving gives nearly the mirror image, with $0.6$ on the upstream side and about $0.09$ downstream at $\tau$. At $\Jp=0.2J$, near the edge of the working range, the switch is still there, but the response is smaller and the reversed direction is less clean [Figs.~\ref{fig:traces}(c) and \ref{fig:traces}(d)].

The contrast $C$ of Eq.~\eqref{eq:C} sums this up in one number: at $\Jp=0.1J$ the drive phase switches it from $+0.92$ to $-0.83$. This is our first result: a resonant drive turns the one-way rule into a directed facilitation step that survives on the lattice, and the drive phase alone sets its direction.

Interestingly, at $\Jp=0.1J$ the seed itself is mostly not used up in this process. It stays a triplet while it flips its neighbor, so facilitation adds excitations instead of moving one. How the two downstream neighbors share the drive depends on $\Jp$. At $\Jp=0$ they flip almost independently, and both can be excited. A finite $\Jp$ takes the state with both excited out of resonance with the drive (Appendix~\ref{app:second}), so they increasingly compete for one excitation, and the response becomes smaller and faster (Fig.~\ref{fig:traces}). If only one of them can flip, the drive couples the seed to both at once with the strength $\sqrt2\,g$, and the maximum occupation comes at $\tau/\sqrt2\approx63/J$ instead of $\tau$.

The drive phase $\varphi$ can also lie between $0$ (in phase) and $\pi$ (antiphase). $C$ then goes smoothly from one direction to the other, roughly as $\cos\varphi$, and passes close to zero halfway. Small phase errors near either end therefore cost little (Appendix~\ref{app:phase}).

\subsection{Where the switch works}\label{sec:window}

\begin{figure}[t]
\includegraphics[width=\columnwidth]{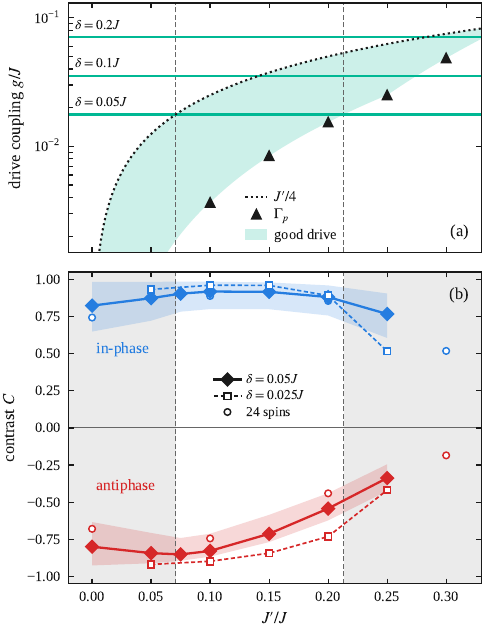}
\caption{Where the switch works. (a) The two limits on the drive coupling $g$. Dotted line: $\Jp/4$, the largest $g$ that leaves the second facilitation step mostly undriven. Triangles: energy width $\Gamma_p$ of the facilitated pair (Appendix~\ref{app:pair}). A good drive lies in the shaded area between the two limits. Horizontal lines: $g$ for $\delta=0.05J$ (thick), $0.1J$ and $0.2J$. Dashed vertical lines, in both panels: where the drive with $\delta=0.05J$ meets the limits. (b) Contrast $C$ at $\tau$ for in-phase (blue) and antiphase (red, rotation pattern) driving. Diamonds and lines: truncated space at $\delta=0.05J$, with the range over integration windows from $\tau/2$ to $1.5\,\tau$ shaded. Squares: the same at $\delta=0.025J$, without this range. Circles: exact results on the 24-spin periodic cluster at $\delta=0.05J$. White region: working range for $\delta=0.05J$. In the grey regions this drive breaks one of the limits.}
\label{fig:window}
\end{figure}

So far we have looked at one drive strength, and mostly at one value of $\Jp$. How far does the result hold? The answer depends on how fast the drive completes a flip compared with everything else that can happen in the lattice. The speed of the flip is set by the drive coupling $g$ of Eq.~\eqref{eq:g}, which grows with the drive amplitude $\delta$. For one clean step it has to meet two conditions. It must be weak enough that the drive stops after one step, and strong enough that this step is finished before the two triplets move away. Both limits are set by $\Jp$.

The first limit is about stopping. Without $\Jp$ every new triplet costs the same energy, so a drive that adds the first one also adds the next, and facilitation runs on through the lattice. A finite $\Jp$ prevents this, because the triplets interact and the next step falls out of resonance by about $\Jp/2$ (Sec.~\ref{sec:resonance}). How far off resonance can the drive still act? The Rabi oscillation has the frequency $2g$, and at a detuning of the same size the flip reaches only half of its full strength. Setting $2g=\Jp/2$ gives $g\approx\Jp/4$ as the largest drive that stops after one step. This limit is not sharp. Even at $\Jp=0.1J$ the drive sometimes excites both downstream neighbors, which adds triplets but does not change the direction (Appendix~\ref{app:second}).

The second limit is about finishing in time. Two neighboring triplets can hop together, and they do so faster and faster with increasing $\Jp$~\cite{Momoi2000,Totsuka2001}. If the pair moves away before the flip is complete, the step is no longer clean, and at larger $\Jp$ the direction suffers too. We measure this motion by the energy width $\Gamma_p$ of the pair, a property of the lattice without the drive (Appendix~\ref{app:pair}). The narrower the width, the longer the pair stays in place~\cite{Mandelstam1945,Deffner2017}, and the flip is fast enough if $g\gtrsim\Gamma_p$.

Figure~\ref{fig:window}(a) puts the two limits together. The dotted line is $\Jp/4$, the triangles are $\Gamma_p$, and a good drive lies in the shaded area between them. The horizontal lines are the coupling $g$ for three drive amplitudes. Both limits grow with $\Jp$, while $g$ depends only on the drive amplitude. Each amplitude is therefore good only in its own range of $\Jp$. A stronger drive needs a larger $\Jp$, where the two limits approach each other and leave less room for the drive.

Figure~\ref{fig:window}(b) shows what this means for the switch. For the drive used here, $\delta=0.05J$, both limits hold in the white region, between the two dashed vertical lines, that is for $\Jp$ between about $0.07J$ and $0.2J$. We call this the working range. It tells where the drive makes one clean step, not where the direction is lost. The two drive phases give opposite contrasts at every $\Jp$ shown, and around $\Jp=0.1J$ the drive phase changes $C$ the most. On the left the drive is too strong to stop after one step. The extra triplets, however, need several steps to reach the other side of the seed, so the direction survives down to $\Jp=0$. On the right the drive is too slow. The triplets move away before the flip is complete, and the contrast falls.

Notably, the two directions are not perfect mirror images. As $\Jp$ grows, the reversed direction loses its contrast first, already inside the working range. The reason is the static $\Jp$, which keeps acting downstream whatever the drive phase (Sec.~\ref{sec:rule}). It spoils the reversal in two ways. The first needs the help of the drive. In antiphase the drive can also move a triplet to a neighboring dimer or create a pair of triplets, and together with a virtual flip by the static $\Jp$ this can leave a triplet on the wrong side. At $\Jp=0.1J$ this is almost the whole story: if we remove these processes by hand, the mirror image is restored (Appendix~\ref{app:parts}). The second needs no such help. At larger $\Jp$ the virtual flips of the static coupling weaken the reversal on their own.

A shorter or longer integration window changes the size of $C$ but not its sign (shaded bands), and small clusters show the same switch (circles). Half the drive amplitude gives a cleaner switch (squares). This holds even at $\Jp=0.2J$, beyond its own working range, so the direction can outlive the clean step on this side too. At larger $\Jp$ the slower flip loses against the motion of the pair, first in phase.

\section{Dissipative regime: the dark state as an absorbing state}\label{sec:open}

Until this point the dynamics was coherent. We now ask what the one-way rule does to the many-body dynamics once coherence is lost, and whether the drive phase still matters. We treat dissipation phenomenologically. The exchange of each dimer is noisy, which causes dephasing, and triplets are reset to singlets. We do not propose a physical source for the reset.

\subsection{From coherent flips to rates}\label{sec:cp}

We let each dimer dephase at a rate $\Gamma_\phi$ and triplets relax to singlets at a rate $\gamma$. The density matrix $\varrho$ then follows the Lindblad equation
\begin{equation}
\begin{split}
\dot\varrho={}&-i[H(t),\varrho]\\
&+\sum_D\Big(\mathcal{D}\big[\sqrt{2\Gamma_\phi}\,P_D\big]\varrho+\sum_{a}\mathcal{D}\big[\sqrt{\gamma}\,\ket{s}\bra{t_a}_D\big]\varrho\Big),
\end{split}
\label{eq:lindblad}
\end{equation}
with $\mathcal{D}[L]\varrho=L\varrho L^\dagger-\{L^\dagger L,\varrho\}/2$, the triplet projector $P_D$ of dimer $D$, and $a=+,0,-$ labeling the three triplets. Neither process acts on a state without triplets. For the decay this assumes an environment much colder than $J$, because a warmer one would also excite singlets~\cite{Clerk2010}.

When dephasing is fast compared with the drive, a flip no longer oscillates. It happens at random times, with a rate that follows from eliminating the coherences, as is standard for strongly dephased Rydberg gases~\cite{Lesanovsky2013,Marcuzzi2014},
\begin{equation}
W=\frac{2g^2}{\Gamma_2},\qquad \Gamma_2=\Gamma_\phi+\frac{3\gamma}{2}.
\label{eq:W}
\end{equation}
Here $\Gamma_2$ is the rate at which the flip loses its coherence. The first part comes from the dephasing, the second from the decay of the triplets before and after the flip. We use $\Gamma_\phi=0.1J$ in what follows, several times larger than $g$. With this choice, $\Gamma_2$ is almost twenty times larger than $W$, so a superposition of singlet and triplet is lost long before the next flip.

A flip can switch a neighbor on or off. An excited dimer switches its neighbor on if it is a singlet, and off again, at the same rate, if it is a triplet. This changes when a third triplet sits next to the two, as happens in an avalanche. The third triplet shifts the energy of the flip, which is then no longer resonant. In Sec.~\ref{sec:window} this stopped facilitation after one clean step, but now we want it to go on. Dephasing makes this possible, because it broadens the resonance. The flip is not blocked but only slower, and at $\Jp=0.1J$ its rate is $0.7\,W$ (Appendix~\ref{app:next}).

Switching off is slower still. The drive can switch off only a pair with total spin 1. Next to a third triplet $\Jp$ mixes the spins, and the pair has this spin only one time in three. The rate for switching off is then $0.7\,W/3$ (Appendix~\ref{app:off}).

Noise opens a second route to a flip. In the static magnet $\Jp$ excites a neighbor only virtually, because the energy $J$ is missing. The drive supplies this energy on purpose, but noise can supply it by chance, if it contains frequencies near $J$~\cite{Clerk2010}. White noise, as in Eq.~\eqref{eq:lindblad}, has equal power at all frequencies, so it does cause such static flips. With noise that has little power near $J$, which we call low-frequency noise, they almost vanish. To give the rate of Eq.~\eqref{eq:W}, the noise must still fluctuate many times within the time $1/\Gamma_\phi$ (Appendix~\ref{app:static}).

The static flips obey the same one-way rule as the in-phase drive, so they act downstream whatever the drive phase. We write their rate as $\epsilon W$. It follows from the same argument as $W$~\cite{Lesanovsky2013,Marcuzzi2014}, because a static flip connects the same two states as a driven one, only with a stronger coupling and far from resonance. For white noise we find $\epsilon\approx0.2$ at $\Jp=0.1J$ (Appendix~\ref{app:static}), so for our drive and dephasing the static flips are a modest correction. At $\Jp=0.2J$ they are almost as fast as the driven ones. In antiphase they would then act downstream almost as often as the drive acts upstream, and the drive phase would no longer set the direction. We therefore work at $\Jp=0.1J$ from here on.

There is one more event, the creation of triplets from nothing. It needs a drive or a bond that can act on singlets. We consider it in Sec.~\ref{sec:seed}, so that we can first follow only the avalanche.

We can now put the rates on the lattice. This lets us follow many triplets on a large lattice for long times, which is out of reach for the full quantum dynamics. At each step of the simulation one event is drawn at random, with a probability proportional to its rate, and the time advances accordingly~\cite{Bortz1975,Gillespie1977}. The drive lets a triplet flip two of its neighbors, the downstream ones in phase and the upstream ones in antiphase. This can be thought of as a contact process~\cite{Harris1974} on the directed graph of Fig.~\ref{fig:rule}(a), in which a triplet can also switch a neighbor off. Its main parameter is
\begin{equation}
\kappa=\frac{W}{\gamma},
\end{equation}
the number of flips that the drive attempts on each of these neighbors during the lifetime of a triplet, as long as no third triplet is near.

\subsection{Spreading from one triplet}\label{sec:spread}

We now place a single triplet in the dark state and follow what happens. Before it decays it can excite its neighbors, and these can excite theirs, so that one triplet may set off a whole avalanche. Does this avalanche survive, and where does it go? We start with the first question.

The survival depends on $\kappa$. We first leave aside the static flips and the spontaneous creation, that is, triplets that appear by themselves (Sec.~\ref{sec:seed}). A triplet acts on two neighbors, so it attempts on average at most $2\kappa$ flips before it decays. For $\kappa<1/2$ this is less than one. The triplets cannot replace themselves, every avalanche dies out, and the system returns to the dark state. When $\kappa$ is large enough, an avalanche can instead keep going and spread through the lattice. In between lies an absorbing-state transition~\cite{Hinrichsen2000}: the system can enter the dark state but not leave it, because without spontaneous creation a triplet can only be created next to another one.

We locate the transition numerically. We start from a single triplet and follow the probability $P(t)$ that any triplet is left after a time $t$. Below the transition $P$ drops to zero, above it $P$ levels off at a finite value, and at the transition it decays as a power law,
\begin{equation}
P(t)\propto t^{-\delta_P}\qquad(\kappa=\kappa_c).
\label{eq:Pt}
\end{equation}
For our rate model this gives $\kappa_c\approx1.40$ (Appendix~\ref{app:kc}). The critical exponents are consistent with directed percolation (Table~\ref{tab:dp}), as conjectured for short-range processes with a single absorbing state and no additional symmetry~\cite{Janssen1981,Grassberger1982,Hinrichsen2000}.

One could ask why the transition lies so far above $\kappa=1/2$. The reason is that a triplet always acts on the same two neighbors. Once it has excited them, further attempts add nothing and can even switch them off again. Even near the transition, where triplets are rare, we find that more than a third of the neighbors on which a triplet acts are already excited. Triplets thus stay close to each other, and this also makes most of the flips slower.

So far the drive phase has not played any role. Reversing every arrow gives the same graph, only shifted by one dimer, so for the driven flips alone both drive phases share the same transition. What the drive phase decides is where the avalanche goes. The downstream neighbors of a dimer lie beside it and the upstream ones beyond its ends. A triplet should therefore first spread sideways in phase and lengthwise in antiphase. To measure this we include all events, compare runs with and without a seed triplet, and look at their difference. The usual measure of how far an avalanche spreads is the mean square distance from the seed~\cite{Hinrichsen2000}. Here we need its direction, so we compare the part across the seed dimer with the part along it,
\begin{equation}
\mathcal{A}(t)=\frac{\sum_i\Delta n_i\,(r_{i\perp}^2-r_{i\parallel}^2)}{\sum_i\Delta n_i\,(r_{i\perp}^2+r_{i\parallel}^2)},
\label{eq:aniso}
\end{equation}
where $\Delta n_i$ is the mean difference in the occupation of dimer $i$, and $r_{i\perp}$ and $r_{i\parallel}$ are its distances from the seed across and along the seed axis. We call $\mathcal{A}$ the anisotropy. $\mathcal{A}=+1$ means spreading only across the seed dimer, and $\mathcal{A}=-1$ only along it.

\begin{figure}[t]
\includegraphics[width=\columnwidth]{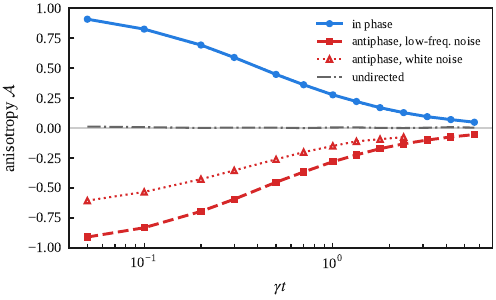}
\caption{Direction of an avalanche started by one triplet, at $\Jp=0.1J$ and at the in-phase transition. Anisotropy $\mathcal{A}$, Eq.~\eqref{eq:aniso}, against time for the in-phase drive (blue, nearly the same for both types of noise) and for the antiphase drive with low-frequency (red, dashed) and white noise (red, dotted). $\mathcal{A}>0$ means spreading across the seed dimer, $\mathcal{A}<0$ along it. Grey: a process without direction, in which a triplet acts on all four neighbors alike. The dotted curve ends where the statistical error becomes too large. Lattice of 1800 dimers.}
\label{fig:aval}
\end{figure}

Figure~\ref{fig:aval} shows how long this direction lasts. Without static flips and spontaneous creation the two drive phases would be exact mirror images, because the shift by one dimer that reverses the arrows also makes the seed perpendicular. For low-frequency noise they nearly are. White noise adds the static flips, which always act downstream. In phase this is also the direction of the drive, so the curve hardly changes. In antiphase the two compete. At early times the anisotropy is then about a third smaller, but it keeps its sign.

With either drive the direction is soon lost. The neighbors of a dimer are perpendicular to it, so what is sideways for the first triplet is lengthwise for the next one. After a few decay times the avalanche spreads almost equally both ways, and $\mathcal{A}$ approaches zero, as for a process without any direction (grey line). The drive phase therefore leaves its mark only on the first steps of an avalanche. Its lasting effect appears when there is no triplet to start from.

\subsection{The lattice without triplets}\label{sec:seed}

\begin{figure}[t]
\includegraphics[width=\columnwidth]{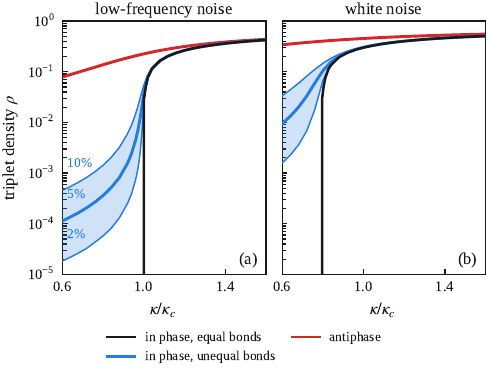}
\caption{The lattice without triplets. Triplet density $\rho$ after a long time against $\kappa/\kappa_c$ at $\Jp=0.1J$, for (a) low-frequency and (b) white noise. Black: in-phase drive with equal bonds, where $\rho$ drops to zero at the transition; in (b) the static flips move it to $0.80\,\kappa_c$. Blue: in-phase drive with random bond errors of $2\%$, $5\%$ and $10\%$. Red: antiphase drive with equal bonds. We tune $\kappa$ while $h/\gamma$ and $\epsilon$ keep their values at the in-phase transition. Lattice of 20\,000 dimers.}
\label{fig:cp}
\end{figure}

In Sec.~\ref{sec:spread} we set the spontaneous creation aside, and an empty lattice stayed dark by assumption. We now ask whether it really stays dark under the drive. The answer depends on the drive phase, and this time the effect does not fade.

In phase, with equal bonds, the assumption is exact. Neither the drive (Sec.~\ref{sec:rule}) nor the noise in the dimer exchange nor the decay [Eq.~\eqref{eq:lindblad}] can act on singlets. The dark state is then exactly absorbing, as the transition of Sec.~\ref{sec:spread} requires.

In antiphase it fails, because the drive can also create pairs of triplets (Sec.~\ref{sec:rule}). Two separate triplets cost $2J$, while one quantum of the drive brings only $\omega\approx J$. Two quanta are nearly enough, and the small energy that is still missing, about $\Jp$, is covered by the dephasing. White noise opens a second way, because it can take the place of one of the two quanta. Thus an empty lattice does not stay empty, and there is no absorbing state left.

We call $h$ the rate at which triplets appear in this way, per dimer. In phase, with equal bonds, $h=0$. Otherwise, like $W$, it is obtained to lowest order in the drive (Appendix~\ref{app:sources}).

Real bonds blur the clear difference between the two phases. The two bonds of a T are never exactly equal, and their difference gives the coupling a small antiphase part, $J'_{-}$ in Eq.~\eqref{eq:H}, even when the drive is in phase. This part acts on singlets too, so pairs can appear in phase as well. Strictly speaking the transition is then gone also in phase, because any spontaneous creation, however rare, keeps the lattice from staying empty. The same happens in Rydberg gases, where off-resonant excitation shifts the system slightly away from the transition~\cite{Gutierrez2017}. What differs between the two drive phases is how often it happens. In phase it is rare, because $J'_{-}$ is only a small fraction of $\Jp$ and the rate grows as its square. For bond errors of $5\%$ and low-frequency noise, triplets appear in phase several hundred times less often than in antiphase (Table~\ref{tab:h}).

What does this mean for the lattice? We add the creation to the simulation, together with the static flips, and count the triplets. Their density $\rho$ is the fraction of dimers that are excited, averaged over a long time. Figure~\ref{fig:cp} shows it in the three cases. In phase with equal bonds (black) it falls to zero at the transition, and below it the lattice is empty. Unequal bonds (blue) round this fall, and the more equal they are, the closer the lattice comes to being empty. In antiphase (red) triplets appear so often that the density stays well above zero at every $\kappa$ we studied, and no trace of the transition is left.

How far apart the two drive phases are depends on the noise. For low-frequency noise [Fig.~\ref{fig:cp}(a)] the in-phase density stays well below the antiphase one up to the transition, for all the bond errors shown. For white noise [Fig.~\ref{fig:cp}(b)] the gap is smaller, because the noise helps to create pairs in phase too, and it narrows as the bond errors grow. To keep the lattice dark, the two bonds of each T should thus be as equal as possible at every moment.

\section{Summary and outlook}\label{sec:outlook}

We have shown that the geometry of a frustrated magnet can provide directed facilitation, and that a periodic drive can switch its direction. In the Shastry-Sutherland lattice the coupling sees the base dimer of each T only through its total spin, which annihilates the singlet. A triplet can therefore excite the dimers beside it, but not those beyond its ends. In the static magnet this happens only virtually, because the energy for a second triplet is missing. A modulation of $\Jp$ that supplies this energy turns the rule into a real directed step. When the two bonds of each T are modulated in antiphase, the drive acts through the spin difference of the base dimer, which does not annihilate the singlet, and the direction reverses. The lattice thus provides the direction, and the phase of the drive selects it. The drive makes one clean step when it is weak enough to stop mostly after it, but strong enough to complete it before the two triplets move away. The reversed direction is less clean, and more so as $\Jp$ grows, because the spin difference also moves triplets and creates pairs, and because the static $\Jp$ still acts in the original direction.

The same rule remains at work when coherence is lost. With dephasing and decay a flip becomes a random event, and the single step turns into a directed contact process that can repeat over many generations. For the driven flips alone, both drive phases share the same transition, because reversing every arrow only shifts the graph by one dimer. The drive phase sets the direction in which an avalanche starts. This direction fades after a few decay times, because neighboring dimers are orthogonal. What lasts is the effect of the drive phase on the state without triplets. In phase, with equal bonds, an empty lattice stays empty whatever the strength and the frequency of the drive, although driven interacting systems generically heat up~\cite{DAlessio2014,Lazarides2014}. This state is then exactly dark, and our rate model has a transition into an absorbing state, consistent with directed percolation. In antiphase the drive keeps creating pairs of triplets, and the transition is washed out. The protection of the dark state rests on the two bonds of each T being equal at every moment, and imperfections that make them unequal weaken it. Even so, when the bonds differ only slightly in strength, triplets appear far less often than in antiphase.

The material closest to our model is $\mathrm{SrCu_2(BO_3)_2}$~\cite{Kageyama1999,Miyahara2003}. It lies, however, at $J'/J\approx0.63$~\cite{Miyahara2003}, far above our working range, and has Dzyaloshinskii-Moriya interactions~\cite{Romhanyi2015}, which we do not include. Artificial quantum matter could be a better place to look for the switch, since there $J'/J$ could be chosen. The Shastry-Sutherland lattice has recently been realized with Rydberg atoms in optical tweezers~\cite{Mkhitaryan2026}, but with Ising interactions, while our mechanism needs an exchange that binds the two spins of a dimer into a singlet. Fermionic atoms in tweezers~\cite{Spar2022,Yan2022} could offer such an exchange. The lattice would have to be built, but if its $J'$ bonds are equal, the one-way rule follows without any added asymmetry. In both drives all dimers move together, as a dilation of the dimer pattern or a rotation of the dimers, so the direction could be switched without control of individual bonds.

More generally, one-way facilitation needs only two ingredients, a coupling that sees one partner only through its total spin and a drive resonant with one extra excitation. Other lattices with an exact dimer state could offer both, and their geometry would then decide how far facilitation can go. In the orthogonal-dimer chain~\cite{Koga2000} it would stop after one step, because the dimers excited by a triplet do not control any other dimer. On the maple-leaf lattice~\cite{Ghosh2022}, if the two bonds of each triangle are equal, a triplet can likewise act on only two of its four neighbors~\cite{Ghosh2023}, and facilitation could spread.

\section*{Data availability}
The data and the code that support the findings of this article are available from the author upon reasonable request.

\appendix
\makeatletter
\@addtoreset{figure}{section}\@addtoreset{table}{section}
\makeatother
\renewcommand{\thefigure}{\Alph{section}\arabic{figure}}
\renewcommand{\thetable}{\Alph{section}\arabic{table}}
\renewcommand{\theHfigure}{app.\Alph{section}\arabic{figure}}
\renewcommand{\theHtable}{app.\Alph{section}\arabic{table}}

\section{Details of the model and protocol}\label{app:model}

\subsection{Sign patterns}\label{app:patterns}

\begin{figure}[t]
\includegraphics{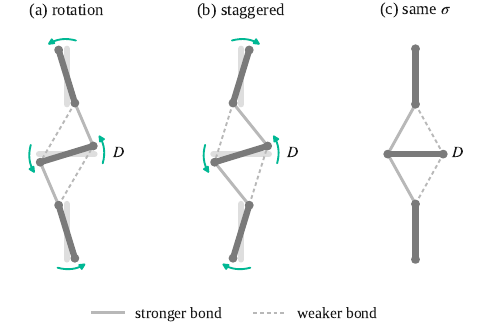}
\caption{Three patterns of the antiphase drive at one instant, for a dimer $D$ and the two dimers that touch its middle. (a) Rotation: all dimers turn the same way. (b) Staggered rotation: neighboring dimers turn in opposite senses. The bonds of $D$ are the same as in (a), but the signs are swapped on every second dimer. (c) Test pattern with the same $\sigma$ on all triangles, set by hand and not by a motion of the dimers.}
\label{fig:patterns}
\end{figure}

The motion of the dimers fixes the sign $\sigma$ on every triangle (Sec.~\ref{sec:H}). A single flip does not depend on $\sigma$, but longer paths through the lattice can. As a test we used a staggered rotation, in which neighboring dimers turn in opposite senses, and a pattern with the same $\sigma$ on all triangles. Figure~\ref{fig:patterns} shows the three patterns. We compare them at the same $\delta$. The direction is the same in all cases (Table~\ref{tab:patterns}). At $\Jp=0.1J$ the contrast $C$ [Eq.~\eqref{eq:C}] hardly changes, while at $0.2J$ it depends visibly on the pattern and is smallest in size for the rotation pattern, used in all main results.

\begin{table}[b]
\caption{Contrast $C$ in antiphase for three sign patterns, in the truncated space of Appendix~\ref{app:space} at $\delta=0.05J$. The rotation pattern is the one used in the main text.}
\label{tab:patterns}
\begin{ruledtabular}
\begin{tabular}{lcc}
pattern & $\Jp=0.1J$ & $\Jp=0.2J$\\
\hline
rotation & $-0.83$ & $-0.54$\\
staggered rotation & $-0.83$ & $-0.60$\\
same $\sigma$ on all triangles & $-0.86$ & $-0.72$\\
\end{tabular}
\end{ruledtabular}
\end{table}

\subsection{Symmetry and parts of the drive}\label{app:parts}

When the two spins of a dimer are exchanged, the singlet changes sign and the triplets do not. The total spin $\Sv_D$ is even under this exchange, so it cannot turn one into the other. The spin difference $\Lv_D$ is odd, so it can do only that. This is the origin of Eq.~\eqref{eq:rule}.

The end spin of the apex dimer is $\Sv_k=(\Sv_K\pm\Lv_K)/2$, where the sign says which end of $K$ it is. The two couplings of Eq.~\eqref{eq:H} then split into
\begin{align}
\Sv_k\cdot\Sv_D &= \tfrac12\,\Sv_K\cdot\Sv_D \pm \tfrac12\,\Lv_K\cdot\Sv_D , \nonumber\\
\Sv_k\cdot\Lv_D &= \tfrac12\,\Sv_K\cdot\Lv_D \pm \tfrac12\,\Lv_K\cdot\Lv_D .
\label{eq:split}
\end{align}
In phase, $\Lv_K\cdot\Sv_D$ flips the apex if the base is a triplet. In antiphase, $\Sv_K\cdot\Lv_D$ is the same term with $K$ and $D$ exchanged: it flips the base if the apex is a triplet. The matrix element is therefore the same, and so are the coupling $g$ and the flip time $\tau$. The product $\Lv_K\cdot\Lv_D$ has no counterpart in phase and is the price of the reversal. It hands a triplet over from one dimer to the other, or creates or removes a pair.

On its own $\Lv_K\cdot\Lv_D$ is off resonance. Together with a virtual flip by the static $\Jp$, however, it adds one triplet in total, which one quantum of the drive can pay for, and a triplet can remain downstream. If we leave $\Lv_K\cdot\Lv_D$ out of the drive, we obtain $C=-0.92$ at $\Jp=0.1J$, the mirror image of the in-phase value. At $\Jp=0.2J$ we obtain $-0.69$, between $-0.54$ for the full drive and the mirror image, $-0.88$. There the static $\Jp$ weakens the reversal even without $\Lv_K\cdot\Lv_D$.

\subsection{Energy of the second and third triplet}\label{app:freq}\label{app:second}

The drive has to be resonant with the triplet that it adds next to the seed (Sec.~\ref{sec:resonance}). To first order in $\Jp$ this triplet costs $J-\Jp/2$. This value is good enough only if its error is small compared with the coupling $g$. To test this we compute the resonance numerically, on the clusters and in the truncated space (Appendix~\ref{app:space}), which agree within a few percent of $g$. We take the seed with the virtual triplets that $\Jp$ adds around it (which we later call the dressed seed), let the in-phase drive act once, and define $\omega_f$ as the mean energy that this adds. Table~\ref{tab:freq} shows that the first-order value works at small $\Jp$, but misses the resonance by a sizable part of $g$ toward the upper end of the working range.

The missing term is of second order in $\Jp$. Virtual flips lower the energy of a single triplet and of a neighboring pair by the same amount, so this shift drops out. In phase, however, the new triplet is shared between the two sides of the seed, and a virtual flip can move it from one side to the other. This raises the resonance by $\Jp^2/4J$. In antiphase the new triplet sits upstream, where the static $\Jp$ of the seed cannot move it. This term is then absent, and the resonance is $\omega_r\simeq J-\Jp/2$. Driving at $\omega_r$ instead of $\omega_f$ changes $C$ by only $0.06$ at $\Jp=0.2J$, and hardly at all at $0.1J$.

\begin{table}[b]
\caption{Energies of the second and third triplet at $\delta=0.05J$: computed resonance $\omega_f$, the error of the first-order value $J-\Jp/2$ and of Eq.~\eqref{eq:wf} in units of the coupling $g=0.0177J$, and the fraction of the total drive strength that goes into third triplets within reach, that is, with a cost within $2g$ of $\omega_f$.}
\label{tab:freq}
\begin{ruledtabular}
\begin{tabular}{ccccc}
 & & \multicolumn{2}{c}{error$/g$} & third triplet,\\
$\Jp/J$ & $\omega_f/J$ & first order & Eq.~\eqref{eq:wf} & fraction within reach\\
\hline
0.05 & 0.9757 & 0.04 & $<0.01$ & 0.63\\
0.075 & 0.9641 & 0.09 & $<0.01$ & 0.11\\
0.10 & 0.9528 & 0.16 & $<0.01$ & 0.01\\
0.15 & 0.9315 & 0.37 & 0.01 & 0.01\\
0.20 & 0.9113 & 0.64 & 0.01 & $<0.01$\\
0.25 & 0.8916 & 0.94 & 0.05 & $<0.01$\\
\end{tabular}
\end{ruledtabular}
\end{table}

After this step the drive should stop, and not add a third triplet. This triplet can appear next to the seed or next to the new one. In both cases it costs, to first order, $\Jp$ more, $\Jp/2$ more or $\Jp/2$ less than $\omega_f$, so the closest it comes to resonance is $\Jp/2$. At a detuning of $2g$ a flip still reaches half of its full strength, so we say that a third triplet is within reach of the drive if its cost differs from $\omega_f$ by less than $2g$. Little should remain within reach once $\Jp/2$ exceeds $2g$, that is, above $\Jp\approx0.07J$ for our drive. To check this we let the drive act once more on the pair. The last column of Table~\ref{tab:freq} shows that the fraction within reach drops from more than half at $\Jp=0.05J$ to almost nothing from $0.1J$ on. The stop is not perfect, because the drive also acts weakly on triplets out of reach. For a seed with only its two downstream neighbors, both are still excited with a probability of up to $0.3$ at $\Jp=0.1J$. The antiphase drive gives qualitatively the same picture.

\section{Details of the coherent dynamics}\label{app:numerics}

\subsection{Truncated space and clusters}\label{app:space}

To approximate the infinite lattice we keep the dimers inside a disk around the seed, and every configuration with at most $N_{\max}$ triplets that the Hamiltonian can reach from the seed. Similar constructions have been used for the $t$-$J$ model~\cite{Bonca2007} and for the spectra of the Shastry-Sutherland model~\cite{Wang2018}. Unless stated otherwise the disk has 13 dimers and $N_{\max}=6$. The seed is a bare triplet $\ket{t_+}$, and we integrate the Schr\"odinger equation by short-time Lanczos propagation, with $\delta=0$ for the undriven reference in Eq.~\eqref{eq:C}. In the working range, one triplet more or less changes $C$ by less than $0.01$ (Table~\ref{tab:conv}). Going from 13 to 25 dimers, with up to four triplets, changes $C$ by less than $0.03$ at $\Jp=0.1J$ and $0.2J$. The truncation is less safe outside the working range. At $\Jp=0$ facilitation runs through many generations, and $C$ still decreases slightly with every triplet we allow. At $\Jp=0.25J$ the pair spreads fast and starts to feel the edge of the disk. We therefore quote these two values as upper bounds on $|C|$. At $\delta=0.025J$ and $\Jp=0.25J$ a disk of 25 dimers changes $C$ by up to about $0.05$. At $\Jp=0.3J$ the contrast depends on the size of the disk, and we quote no value.

We compare with the exact dynamics on periodic clusters of 16, 20 and 24 spins. The same truncation, applied to the 20- and 24-spin clusters, reproduces the exact contrast within $0.02$. All clusters show the switch, but in general with a smaller contrast (Table~\ref{tab:conv}). The reason is that facilitation reaches the other side of the seed by going around closed loops of the directed graph, and the periodic boundaries add such loops. In the infinite lattice every dimer lies on four loops of four dimers. On the 16- and 24-spin clusters it lies on eight and six, and the 20-spin cluster adds loops of six dimers.

\begin{table}[b]
\caption{Contrast $C$ at $\delta=0.05J$, in the truncated space for different numbers of triplets and on periodic clusters. The main results use up to six triplets.}
\label{tab:conv}
\begin{ruledtabular}
\begin{tabular}{lcccc}
 & \multicolumn{2}{c}{$\Jp=0.1J$} & \multicolumn{2}{c}{$\Jp=0.2J$}\\
 & in phase & antiphase & in phase & antiphase\\
\hline
up to 5 triplets & $+0.93$ & $-0.83$ & $+0.89$ & $-0.55$\\
up to 6 triplets & $+0.92$ & $-0.83$ & $+0.88$ & $-0.54$\\
up to 7 triplets & $+0.91$ & $-0.83$ & $+0.88$ & $-0.54$\\
\hline
16 spins & $+0.86$ & $-0.72$ & $+0.88$ & $-0.44$\\
20 spins & $+0.91$ & $-0.80$ & $+0.81$ & $-0.45$\\
24 spins & $+0.89$ & $-0.74$ & $+0.86$ & $-0.44$\\
\end{tabular}
\end{ruledtabular}
\end{table}

\subsection{Intermediate drive phase}\label{app:phase}

\begin{figure}[t]
\includegraphics[width=\columnwidth]{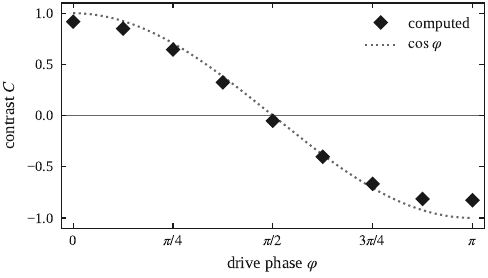}
\caption{Contrast $C$ of Eq.~\eqref{eq:C} against the drive phase $\varphi$, from in phase ($\varphi=0$) to antiphase ($\varphi=\pi$), at $\Jp=0.1J$ and $\delta=0.05J$. Diamonds: truncated space with up to six triplets. Dotted line: $\cos\varphi$.}
\label{fig:phase}
\end{figure}

For a drive phase $\varphi$, one bond is driven as $\cos\omega t$ and the other as $\cos(\omega t+\varphi)$. The in-phase and antiphase parts of the drive then have the amplitudes $\delta\cos(\varphi/2)$ and $\delta\sin(\varphi/2)$. The first excites the downstream neighbors and the second the upstream ones, and at short times each response grows with the square of its amplitude. This gives $C\simeq\cos^2(\varphi/2)-\sin^2(\varphi/2)=\cos\varphi$. Figure~\ref{fig:phase} shows that the computed contrast stays close to this curve. The largest difference is at $\varphi=\pi$, where the reversal is not perfect (Sec.~\ref{sec:window}).

\subsection{Limit of the working range}\label{app:pair}

One of the limits in Sec.~\ref{sec:window} is $g\gtrsim\Gamma_p$: the drive must finish the flip before the two triplets move apart. Here we explain why the energy width $\Gamma_p$ of the pair measures this motion, compute it, and test the limit.

The static $\Jp$ moves two neighboring triplets by correlated hopping~\cite{Totsuka2001}. How fast a state changes is set by the spread of its energy. If the energy of the pair has the standard deviation $\Gamma_p$, then without the drive the pair is still intact after a short time $t$ with the probability $1-\Gamma_p^2t^2$, and it needs at least the time $\pi/(2\Gamma_p)$ to reach a state orthogonal to the initial one, that is, to be lost completely~\cite{Mandelstam1945,Deffner2017}. The flip takes $\tau=\pi/(2g)$. For $g\gtrsim\Gamma_p$ the pair therefore cannot be lost completely before the flip is finished.

To compute $\Gamma_p$ we create the pair as the drive does, by letting the in-phase drive act once on the dressed seed. This adds a triplet, but it also leaves a small part with only one triplet. The two parts differ in energy by about $J$. This difference has nothing to do with the motion of the pair, but it would dominate the width. We therefore keep only the part with two triplets, whose energy is close to $2J$, and normalize it to one. In practice we keep energies between $1.5J$ and $2.5J$, halfway to the states with one and three triplets. Up to $\Jp=0.2J$ the result does not depend on these borders. For this state, $\ket{\phi_2}$, and the static Hamiltonian $H$,
\begin{equation}
\Gamma_p^2=\bra{\phi_2}H^2\ket{\phi_2}-\bra{\phi_2}H\ket{\phi_2}^2 .
\label{eq:Gp}
\end{equation}
We use a disk of 25 dimers with up to five triplets. Beyond $\Jp=0.2J$ states with two and three triplets are less well separated in energy, and $\Gamma_p$ is uncertain by up to about $30\%$.

The result is shown by the triangles in Fig.~\ref{fig:window}(a). The width grows as $\Jp^2/J$, because the correlated hopping is of second order in $\Jp$~\cite{Totsuka2001}, with a computed prefactor of about $0.37$. It reaches the coupling $g$ of our drive at $\Jp\approx0.2J$, which sets the upper end of the working range. The antiphase pair is about $20\%$ wider, which moves this limit by only $0.01J$, so we use the in-phase width for both drives. The lower edge of the shaded area connects the triangles and is extrapolated below $0.1J$ and above $0.3J$.

\begin{figure}[t]
\includegraphics[width=\columnwidth]{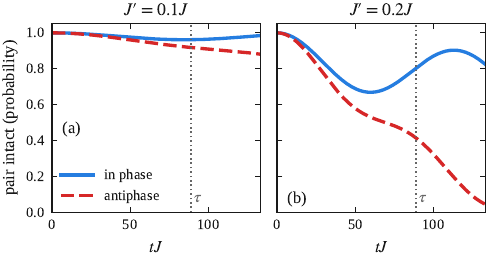}
\caption{Test of the limit $g\gtrsim\Gamma_p$. Probability that the pair created by the drive is still intact at the time $t$ after the drive is switched off, (a) inside the working range and (b) at its upper end. The antiphase pair is created with $\Sv_K\cdot\Lv_D$ only. Dotted line: time $\tau$ that a flip takes at $\delta=0.05J$. Disk of 25 dimers with up to four triplets.}
\label{fig:pair}
\end{figure}

Figure~\ref{fig:pair} tests the limit. We create the pair, switch the drive off, and follow the probability that the pair is still intact. At $\Jp=0.1J$, inside the working range, both pairs are nearly intact after the time $\tau$ that a flip takes. At $\Jp=0.2J$, where $g\approx\Gamma_p$, a sizable part is lost, more in antiphase than in phase, and the step is no longer clean. The direction survives, however, because the upstream neighbor stays excited when the seed leaves.

\section{From coherent flips to rates}\label{app:rates}

An avalanche can involve thousands of dimers, too many for the full quantum dynamics. In Sec.~\ref{sec:open} we therefore proceed in two steps. We first use quantum mechanics to find how often each event happens, that is, its rate. We then put these rates on a large lattice and follow the triplets with a Monte Carlo simulation.

\subsection{Flips next to a third triplet}\label{app:next}

The first flip is resonant with the drive. The next one is not, because the third triplet interacts with the pair. To first order in $\Jp$ it costs $\Jp/2$ less, $\Jp/2$ more or $\Jp$ more than $\omega_f$ (Appendix~\ref{app:second}). At $\Jp=0.1J$ the next flip is thus detuned by $\Delta=0.05J$ or $0.1J$.

Without dephasing the resonance has the width $2g\approx0.035J$. Both detunings are larger, so the next flip reaches at most a third of its full strength.

With dephasing the resonance is broader. Its width is $\Gamma_2$ of Eq.~\eqref{eq:W}, here about $0.11J$. A detuned flip has the rate~\cite{Lesanovsky2013,Marcuzzi2014}
\begin{equation}
W(\Delta)=\frac{W}{1+(\Delta/\Gamma_2)^2}.
\label{eq:Wdet}
\end{equation}
This gives $0.8\,W$ for $\Delta=0.05J$ and $0.5\,W$ for $\Delta=0.1J$. The smaller detuning has the weight $2/3$ and the larger one $1/3$, so the average rate is $0.7\,W$. We use it for every driven flip next to a third triplet.

\subsection{Switching off and test of the rates}\label{app:off}

The drive can switch off a pair only if its total spin is 1, as it is for a pair just created. A third triplet next to the pair changes this, because $\Jp$ mixes the three spins within a time of order $1/\Jp$, much faster than a flip. The total spin of all three stays 1, but there are three ways to form it, in which the pair has spin 0, 1 or 2. All three become equally likely, so the pair has the required spin 1 only in one case out of three. This gives the factor $1/3$.

\begin{figure}[t]
\includegraphics[width=\columnwidth]{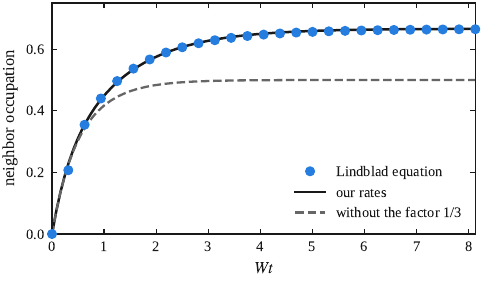}
\caption{Test of the rates. Mean occupation of the two downstream neighbors of a triplet at $\Jp=0.1J$, $\delta=0.05J$ and $\Gamma_\phi=0.1J$, without decay. Circles: Lindblad equation in the rotating-wave approximation, without static flips. Solid line: our rates. Dashed line: the same rates without the factor $1/3$.}
\label{fig:rates}
\end{figure}

We test the rates on small systems, for which the Lindblad equation can be solved. For two dimers only $W$ matters. At $\Jp=0.1J$ and $\Gamma_\phi=0.1J$ the occupation from the Lindblad equation follows this rate, together with the static flips (Appendix~\ref{app:static}), within $0.03$. For a triplet with its two downstream neighbors all the driven rates matter. Under the in-phase drive they agree with the Lindblad equation within $0.02$ (Fig.~\ref{fig:rates}), while without the factor $1/3$ they would clearly miss the final occupation. In antiphase a single flip has the same matrix element (Appendix~\ref{app:parts}), so we use the same rates.

\subsection{Static flips and noise}\label{app:static}

A static flip connects the same two states as a driven one, with two differences. The static coupling is stronger than the drive by the factor $2\Jp/\delta$, and it is far from resonance, by $\Delta\simeq J-\Jp/2$. Noise at this energy makes the flip real~\cite{Clerk2010}. Its rate has the form of Eq.~\eqref{eq:Wdet},
\begin{equation}
W_{\rm st}=\frac{\Jp^2\,\Gamma_\phi}{\Delta^2+\Gamma_\phi^2}.
\label{eq:Wst}
\end{equation}
Only $\Gamma_\phi$ enters, because the decay cannot supply the missing energy. To check it, we solve the Lindblad equation for one triplet next to one singlet, without the drive, and read off the rate at which the singlet is excited. It agrees well with Eq.~\eqref{eq:Wst}. Dividing by $W$ gives $\epsilon\approx0.2$ at $\Jp=0.1J$. The rate of the static flips grows as $\Jp^2$, while $W$ does not depend on $\Jp$, so at $\Jp=0.2J$ they are almost as fast as the driven ones. A static flip is already far from resonance, so a third triplet does not slow it further. Only the factor $1/3$ for switching off remains.

These values are for white noise. Low-frequency noise is the case in which the static flips are absent, while the drive still flips triplets at the rate $W$. For this the noise must be neither too fast nor too slow. If it fluctuates as fast as $1/J$, it contains the energy $J$ and causes static flips by itself. If it is slower than $1/\Gamma_\phi$, it no longer averages out during a flip, and Eq.~\eqref{eq:W} does not hold~\cite{Kubo1954}. For $\Gamma_\phi=0.1J$ the noise must thus vary on a time scale between $1/J$ and $10/J$.

\section{Details of the dissipative dynamics}\label{app:cp}

\subsection{Locating the transition}\label{app:kc}

\begin{table}[t]
\caption{Exponents at $\kappa_c$ compared with directed percolation in two space dimensions~\cite{Lubeck2004}: survival probability $P\propto t^{-\delta_P}$, number of triplets $N\propto t^{\theta}$, mean square distance from the seed $R^2\propto t^{2/z}$, and stationary density at a small creation rate, $\rho\propto h^{\beta/\sigma}$. The errors of $\delta_P$, $\theta$ and $z$ follow from that of $\kappa_c$.}
\label{tab:dp}
\begin{ruledtabular}
\begin{tabular}{lcc}
exponent & this work & directed percolation\\
\hline
$\delta_P$ & $0.44\pm0.03$ & $0.4505$\\
$\theta$ & $0.24\pm0.05$ & $0.2295$\\
$z$ & $1.78\pm0.01$ & $1.766$\\
$\beta/\sigma$ & $0.26\pm0.01$ & $0.268$\\
\end{tabular}
\end{ruledtabular}
\end{table}

\begin{figure}[t]
\includegraphics[width=\columnwidth]{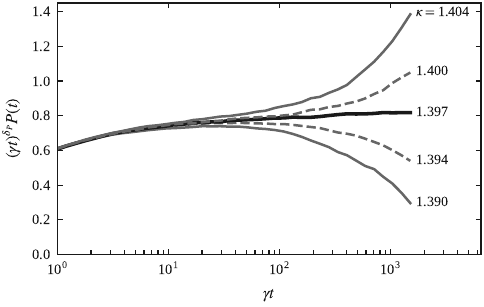}
\caption{Locating the transition. Survival probability $P(t)$ of an avalanche, multiplied by $(\gamma t)^{\delta_P}$ with $\delta_P=0.4505$ of directed percolation, for the values of $\kappa$ given at the curves. At the transition the curve levels off. Lattice of 80\,000 dimers.}
\label{fig:surv}
\end{figure}

At the transition the survival probability $P(t)$ and the number of triplets $N(t)$ are both power laws. Figure~\ref{fig:surv} shows $P(t)$ multiplied by the power of time expected for directed percolation. The curve falls below the transition, rises above it, and stays flat at $\kappa_c$. To find $\kappa_c$ without assuming this power, we look for the value of $\kappa$ at which the slopes of $P(t)$ and $N(t)$ on a logarithmic scale stop changing with time. Four fit windows up to $t=1500/\gamma$ give $\kappa_c=1.397\pm0.001$. The exponents at $\kappa_c$ are consistent with directed percolation (Table~\ref{tab:dp}).

The value of $\kappa_c$ depends on the details of the rates, but the nature of the transition does not. We also leave out the hopping of pairs (Sec.~\ref{sec:window}), which is much slower than the decay because of the dephasing.

\subsection{Spontaneous creation of triplets}\label{app:seed}\label{app:sources}

\begin{table}[b]
\caption{Creation rate at $\Jp=0.1J$, in phase with random bond errors of $5\%$ and in antiphase with equal bonds. $h/\gamma$ is the number of triplets created per dimer during the lifetime of a triplet, at the in-phase transition, where $\gamma=0.0042J$ for low-frequency and $0.0052J$ for white noise.}
\label{tab:h}
\begin{ruledtabular}
\begin{tabular}{lcc}
 & in phase & antiphase\\
\hline
$n_{\rm v}$ & $1.3\times10^{-5}$ & $0.0023$\\
$W_2/J$ & $0.0023$ & $0.031$\\
\hline
$h/\gamma$, low-frequency noise & $2.1\times10^{-5}$ & $0.019$\\
$h/\gamma$, white noise & $1.0\times10^{-3}$ & $0.19$\\
\end{tabular}
\end{ruledtabular}
\end{table}

One quantum of the drive cannot pay for a pair of triplets, so pairs first exist only virtually. Perturbation theory gives their number~\cite{Sakurai2020}. The antiphase drive couples two neighboring singlets to a pair with the matrix element $(\sqrt3/2)J'_{-}$ [Eq.~\eqref{eq:split}], where $\sqrt3$ comes from the three components of the spin. The pair costs $E=2J-\Jp$. The drive $\delta\cos\omega t$ has two halves of amplitude $\delta/2$, one that brings a quantum and one that takes it away, so the missing energy is $E-\omega$ or $E+\omega$. A dimer can be excited together with any of its four neighbors, and the number of virtual triplets per dimer is
\begin{equation}
n_{\rm v}=4\left(\frac{\sqrt3}{4}\,\delta\right)^{\!2}\bigg[\frac{1}{(E-\omega)^2}+\frac{1}{(E+\omega)^2}\bigg].
\label{eq:nv}
\end{equation}
In phase with equal bonds there are no virtual triplets. With random bond errors of relative size $b$ their number becomes $(b^2/2)(n_{\rm v}+3\Jp^2/E^2)$, with $n_{\rm v}$ of Eq.~\eqref{eq:nv} and a second term from the static $\Jp$.

A virtual triplet becomes real in three ways. The decay can remove its partner, at the rate $\gamma$, and leaves a single triplet. A second quantum of the drive can supply the missing energy, at a rate $W_2$, and leaves two triplets on parallel dimers. White noise can supply it too, at the rate $4\Gamma_\phi$, and leaves two neighboring triplets. The last two rates follow from Fermi's golden rule~\cite{Sakurai2020}, with a level broadened by the dephasing of both triplets. Together,
\begin{equation}
h\simeq n_{\rm v}\,(\gamma+W_2+4\Gamma_\phi),
\label{eq:h}
\end{equation}
without the last term for low-frequency noise. Table~\ref{tab:h} lists the values.

We calculate $W_2$ numerically on clusters of 36 to 52 spins, keeping up to four triplets. It no longer changes with size, and a fifth triplet changes it by less than $1\%$.
\bibliography{refs_v11}

\begin{thebibliography}{51}%
\makeatletter
\providecommand \@ifxundefined [1]{%
 \@ifx{#1\undefined}
}%
\providecommand \@ifnum [1]{%
 \ifnum #1\expandafter \@firstoftwo
 \else \expandafter \@secondoftwo
 \fi
}%
\providecommand \@ifx [1]{%
 \ifx #1\expandafter \@firstoftwo
 \else \expandafter \@secondoftwo
 \fi
}%
\providecommand \natexlab [1]{#1}%
\providecommand \enquote  [1]{``#1''}%
\providecommand \bibnamefont  [1]{#1}%
\providecommand \bibfnamefont [1]{#1}%
\providecommand \citenamefont [1]{#1}%
\providecommand \href@noop [0]{\@secondoftwo}%
\providecommand \href [0]{\begingroup \@sanitize@url \@href}%
\providecommand \@href[1]{\@@startlink{#1}\@@href}%
\providecommand \@@href[1]{\endgroup#1\@@endlink}%
\providecommand \@sanitize@url [0]{\catcode `\\12\catcode `\$12\catcode
  `\&12\catcode `\#12\catcode `\^12\catcode `\_12\catcode `\%12\relax}%
\providecommand \@@startlink[1]{}%
\providecommand \@@endlink[0]{}%
\providecommand \url  [0]{\begingroup\@sanitize@url \@url }%
\providecommand \@url [1]{\endgroup\@href {#1}{\urlprefix }}%
\providecommand \urlprefix  [0]{URL }%
\providecommand \Eprint [0]{\href }%
\providecommand \doibase [0]{https://doi.org/}%
\providecommand \selectlanguage [0]{\@gobble}%
\providecommand \bibinfo  [0]{\@secondoftwo}%
\providecommand \bibfield  [0]{\@secondoftwo}%
\providecommand \translation [1]{[#1]}%
\providecommand \BibitemOpen [0]{}%
\providecommand \bibitemStop [0]{}%
\providecommand \bibitemNoStop [0]{.\EOS\space}%
\providecommand \EOS [0]{\spacefactor3000\relax}%
\providecommand \BibitemShut  [1]{\csname bibitem#1\endcsname}%
\let\auto@bib@innerbib\@empty
\bibitem [{\citenamefont {Ritort}\ and\ \citenamefont
  {Sollich}(2003)}]{Ritort2003}%
  \BibitemOpen
  \bibfield  {author} {\bibinfo {author} {\bibfnamefont {F.}~\bibnamefont
  {Ritort}}\ and\ \bibinfo {author} {\bibfnamefont {P.}~\bibnamefont
  {Sollich}},\ }\bibfield  {title} {\bibinfo {title} {Glassy dynamics of
  kinetically constrained models},\ }\href@noop {} {\bibfield  {journal}
  {\bibinfo  {journal} {Adv. Phys.}\ }\textbf {\bibinfo {volume} {52}},\
  \bibinfo {pages} {219} (\bibinfo {year} {2003})}\BibitemShut {NoStop}%
\bibitem [{\citenamefont {Lesanovsky}\ and\ \citenamefont
  {Garrahan}(2013)}]{Lesanovsky2013}%
  \BibitemOpen
  \bibfield  {author} {\bibinfo {author} {\bibfnamefont {I.}~\bibnamefont
  {Lesanovsky}}\ and\ \bibinfo {author} {\bibfnamefont {J.~P.}\ \bibnamefont
  {Garrahan}},\ }\bibfield  {title} {\bibinfo {title} {Kinetic constraints,
  hierarchical relaxation, and onset of glassiness in strongly interacting and
  dissipative {Rydberg} gases},\ }\href
  {https://doi.org/10.1103/PhysRevLett.111.215305} {\bibfield  {journal}
  {\bibinfo  {journal} {Phys. Rev. Lett.}\ }\textbf {\bibinfo {volume} {111}},\
  \bibinfo {pages} {215305} (\bibinfo {year} {2013})}\BibitemShut {NoStop}%
\bibitem [{\citenamefont {Valado}\ \emph {et~al.}(2016)\citenamefont {Valado},
  \citenamefont {Simonelli}, \citenamefont {Hoogerland}, \citenamefont
  {Lesanovsky}, \citenamefont {Garrahan}, \citenamefont {Arimondo},
  \citenamefont {Ciampini},\ and\ \citenamefont {Morsch}}]{Valado2016}%
  \BibitemOpen
  \bibfield  {author} {\bibinfo {author} {\bibfnamefont {M.~M.}\ \bibnamefont
  {Valado}}, \bibinfo {author} {\bibfnamefont {C.}~\bibnamefont {Simonelli}},
  \bibinfo {author} {\bibfnamefont {M.~D.}\ \bibnamefont {Hoogerland}},
  \bibinfo {author} {\bibfnamefont {I.}~\bibnamefont {Lesanovsky}}, \bibinfo
  {author} {\bibfnamefont {J.~P.}\ \bibnamefont {Garrahan}}, \bibinfo {author}
  {\bibfnamefont {E.}~\bibnamefont {Arimondo}}, \bibinfo {author}
  {\bibfnamefont {D.}~\bibnamefont {Ciampini}},\ and\ \bibinfo {author}
  {\bibfnamefont {O.}~\bibnamefont {Morsch}},\ }\bibfield  {title} {\bibinfo
  {title} {Experimental observation of controllable kinetic constraints in a
  cold atomic gas},\ }\href {https://doi.org/10.1103/PhysRevA.93.040701}
  {\bibfield  {journal} {\bibinfo  {journal} {Phys. Rev. A}\ }\textbf {\bibinfo
  {volume} {93}},\ \bibinfo {pages} {040701(R)} (\bibinfo {year}
  {2016})}\BibitemShut {NoStop}%
\bibitem [{\citenamefont {Helmrich}\ \emph {et~al.}(2020)\citenamefont
  {Helmrich}, \citenamefont {Arias}, \citenamefont {Lochead}, \citenamefont
  {Wintermantel}, \citenamefont {Buchhold}, \citenamefont {Diehl},\ and\
  \citenamefont {Whitlock}}]{Helmrich2020}%
  \BibitemOpen
  \bibfield  {author} {\bibinfo {author} {\bibfnamefont {S.}~\bibnamefont
  {Helmrich}}, \bibinfo {author} {\bibfnamefont {A.}~\bibnamefont {Arias}},
  \bibinfo {author} {\bibfnamefont {G.}~\bibnamefont {Lochead}}, \bibinfo
  {author} {\bibfnamefont {T.~M.}\ \bibnamefont {Wintermantel}}, \bibinfo
  {author} {\bibfnamefont {M.}~\bibnamefont {Buchhold}}, \bibinfo {author}
  {\bibfnamefont {S.}~\bibnamefont {Diehl}},\ and\ \bibinfo {author}
  {\bibfnamefont {S.}~\bibnamefont {Whitlock}},\ }\bibfield  {title} {\bibinfo
  {title} {Signatures of self-organized criticality in an ultracold atomic
  gas},\ }\href@noop {} {\bibfield  {journal} {\bibinfo  {journal} {Nature}\
  }\textbf {\bibinfo {volume} {577}},\ \bibinfo {pages} {481} (\bibinfo {year}
  {2020})}\BibitemShut {NoStop}%
\bibitem [{\citenamefont {Marcuzzi}\ \emph {et~al.}(2016)\citenamefont
  {Marcuzzi}, \citenamefont {Buchhold}, \citenamefont {Diehl},\ and\
  \citenamefont {Lesanovsky}}]{Marcuzzi2016}%
  \BibitemOpen
  \bibfield  {author} {\bibinfo {author} {\bibfnamefont {M.}~\bibnamefont
  {Marcuzzi}}, \bibinfo {author} {\bibfnamefont {M.}~\bibnamefont {Buchhold}},
  \bibinfo {author} {\bibfnamefont {S.}~\bibnamefont {Diehl}},\ and\ \bibinfo
  {author} {\bibfnamefont {I.}~\bibnamefont {Lesanovsky}},\ }\bibfield  {title}
  {\bibinfo {title} {Absorbing state phase transition with competing quantum
  and classical fluctuations},\ }\href@noop {} {\bibfield  {journal} {\bibinfo
  {journal} {Phys. Rev. Lett.}\ }\textbf {\bibinfo {volume} {116}},\ \bibinfo
  {pages} {245701} (\bibinfo {year} {2016})}\BibitemShut {NoStop}%
\bibitem [{\citenamefont {Buchhold}\ \emph {et~al.}(2017)\citenamefont
  {Buchhold}, \citenamefont {Everest}, \citenamefont {Marcuzzi}, \citenamefont
  {Lesanovsky},\ and\ \citenamefont {Diehl}}]{Buchhold2017}%
  \BibitemOpen
  \bibfield  {author} {\bibinfo {author} {\bibfnamefont {M.}~\bibnamefont
  {Buchhold}}, \bibinfo {author} {\bibfnamefont {B.}~\bibnamefont {Everest}},
  \bibinfo {author} {\bibfnamefont {M.}~\bibnamefont {Marcuzzi}}, \bibinfo
  {author} {\bibfnamefont {I.}~\bibnamefont {Lesanovsky}},\ and\ \bibinfo
  {author} {\bibfnamefont {S.}~\bibnamefont {Diehl}},\ }\bibfield  {title}
  {\bibinfo {title} {Nonequilibrium effective field theory for absorbing state
  phase transitions in driven open quantum spin systems},\ }\href@noop {}
  {\bibfield  {journal} {\bibinfo  {journal} {Phys. Rev. B}\ }\textbf {\bibinfo
  {volume} {95}},\ \bibinfo {pages} {014308} (\bibinfo {year}
  {2017})}\BibitemShut {NoStop}%
\bibitem [{\citenamefont {J{\"a}ckle}\ and\ \citenamefont
  {Eisinger}(1991)}]{Jackle1991}%
  \BibitemOpen
  \bibfield  {author} {\bibinfo {author} {\bibfnamefont {J.}~\bibnamefont
  {J{\"a}ckle}}\ and\ \bibinfo {author} {\bibfnamefont {S.}~\bibnamefont
  {Eisinger}},\ }\bibfield  {title} {\bibinfo {title} {A hierarchically
  constrained kinetic {Ising} model},\ }\href@noop {} {\bibfield  {journal}
  {\bibinfo  {journal} {Z. Phys. B}\ }\textbf {\bibinfo {volume} {84}},\
  \bibinfo {pages} {115} (\bibinfo {year} {1991})}\BibitemShut {NoStop}%
\bibitem [{\citenamefont {van Horssen}\ \emph {et~al.}(2015)\citenamefont {van
  Horssen}, \citenamefont {Levi},\ and\ \citenamefont
  {Garrahan}}]{vanHorssen2015}%
  \BibitemOpen
  \bibfield  {author} {\bibinfo {author} {\bibfnamefont {M.}~\bibnamefont {van
  Horssen}}, \bibinfo {author} {\bibfnamefont {E.}~\bibnamefont {Levi}},\ and\
  \bibinfo {author} {\bibfnamefont {J.~P.}\ \bibnamefont {Garrahan}},\
  }\bibfield  {title} {\bibinfo {title} {Dynamics of many-body localization in
  a translation-invariant quantum glass model},\ }\href@noop {} {\bibfield
  {journal} {\bibinfo  {journal} {Phys. Rev. B}\ }\textbf {\bibinfo {volume}
  {92}},\ \bibinfo {pages} {100305(R)} (\bibinfo {year} {2015})}\BibitemShut
  {NoStop}%
\bibitem [{\citenamefont {Pancotti}\ \emph {et~al.}(2020)\citenamefont
  {Pancotti}, \citenamefont {Giudice}, \citenamefont {Cirac}, \citenamefont
  {Garrahan},\ and\ \citenamefont {Ba{\~n}uls}}]{Pancotti2020}%
  \BibitemOpen
  \bibfield  {author} {\bibinfo {author} {\bibfnamefont {N.}~\bibnamefont
  {Pancotti}}, \bibinfo {author} {\bibfnamefont {G.}~\bibnamefont {Giudice}},
  \bibinfo {author} {\bibfnamefont {J.~I.}\ \bibnamefont {Cirac}}, \bibinfo
  {author} {\bibfnamefont {J.~P.}\ \bibnamefont {Garrahan}},\ and\ \bibinfo
  {author} {\bibfnamefont {M.~C.}\ \bibnamefont {Ba{\~n}uls}},\ }\bibfield
  {title} {\bibinfo {title} {Quantum {East} model: Localization, nonthermal
  eigenstates, and slow dynamics},\ }\href@noop {} {\bibfield  {journal}
  {\bibinfo  {journal} {Phys. Rev. X}\ }\textbf {\bibinfo {volume} {10}},\
  \bibinfo {pages} {021051} (\bibinfo {year} {2020})}\BibitemShut {NoStop}%
\bibitem [{\citenamefont {Valencia-Tortora}\ \emph {et~al.}(2024)\citenamefont
  {Valencia-Tortora}, \citenamefont {Pancotti}, \citenamefont {Fleischhauer},
  \citenamefont {Bernien},\ and\ \citenamefont {Marino}}]{ValenciaTortora2024}%
  \BibitemOpen
  \bibfield  {author} {\bibinfo {author} {\bibfnamefont {R.~J.}\ \bibnamefont
  {Valencia-Tortora}}, \bibinfo {author} {\bibfnamefont {N.}~\bibnamefont
  {Pancotti}}, \bibinfo {author} {\bibfnamefont {M.}~\bibnamefont
  {Fleischhauer}}, \bibinfo {author} {\bibfnamefont {H.}~\bibnamefont
  {Bernien}},\ and\ \bibinfo {author} {\bibfnamefont {J.}~\bibnamefont
  {Marino}},\ }\bibfield  {title} {\bibinfo {title} {Rydberg platform for
  nonergodic chiral quantum dynamics},\ }\href
  {https://doi.org/10.1103/PhysRevLett.132.223201} {\bibfield  {journal}
  {\bibinfo  {journal} {Phys. Rev. Lett.}\ }\textbf {\bibinfo {volume} {132}},\
  \bibinfo {pages} {223201} (\bibinfo {year} {2024})}\BibitemShut {NoStop}%
\bibitem [{\citenamefont {Wang}\ \emph {et~al.}(2025)\citenamefont {Wang},
  \citenamefont {Wang}, \citenamefont {Panja}, \citenamefont {Wang},\ and\
  \citenamefont {Liang}}]{Wang2025}%
  \BibitemOpen
  \bibfield  {author} {\bibinfo {author} {\bibfnamefont {Y.}~\bibnamefont
  {Wang}}, \bibinfo {author} {\bibfnamefont {J.}~\bibnamefont {Wang}}, \bibinfo
  {author} {\bibfnamefont {A.}~\bibnamefont {Panja}}, \bibinfo {author}
  {\bibfnamefont {X.}~\bibnamefont {Wang}},\ and\ \bibinfo {author}
  {\bibfnamefont {Q.-Y.}\ \bibnamefont {Liang}},\ }\bibfield  {title} {\bibinfo
  {title} {Directional transport in {Rydberg} atom arrays via kinetic
  constraints and temporal modulation},\ }\href
  {https://doi.org/10.1103/PhysRevResearch.7.L022035} {\bibfield  {journal}
  {\bibinfo  {journal} {Phys. Rev. Res.}\ }\textbf {\bibinfo {volume} {7}},\
  \bibinfo {pages} {L022035} (\bibinfo {year} {2025})}\BibitemShut {NoStop}%
\bibitem [{\citenamefont {McClarty}\ \emph {et~al.}(2020)\citenamefont
  {McClarty}, \citenamefont {Haque}, \citenamefont {Sen},\ and\ \citenamefont
  {Richter}}]{McClarty2020}%
  \BibitemOpen
  \bibfield  {author} {\bibinfo {author} {\bibfnamefont {P.~A.}\ \bibnamefont
  {McClarty}}, \bibinfo {author} {\bibfnamefont {M.}~\bibnamefont {Haque}},
  \bibinfo {author} {\bibfnamefont {A.}~\bibnamefont {Sen}},\ and\ \bibinfo
  {author} {\bibfnamefont {J.}~\bibnamefont {Richter}},\ }\bibfield  {title}
  {\bibinfo {title} {Disorder-free localization and many-body quantum scars
  from magnetic frustration},\ }\href
  {https://doi.org/10.1103/PhysRevB.102.224303} {\bibfield  {journal} {\bibinfo
   {journal} {Phys. Rev. B}\ }\textbf {\bibinfo {volume} {102}},\ \bibinfo
  {pages} {224303} (\bibinfo {year} {2020})}\BibitemShut {NoStop}%
\bibitem [{\citenamefont {Lee}\ \emph {et~al.}(2021)\citenamefont {Lee},
  \citenamefont {Pal},\ and\ \citenamefont {Changlani}}]{Lee2021}%
  \BibitemOpen
  \bibfield  {author} {\bibinfo {author} {\bibfnamefont {K.}~\bibnamefont
  {Lee}}, \bibinfo {author} {\bibfnamefont {A.}~\bibnamefont {Pal}},\ and\
  \bibinfo {author} {\bibfnamefont {H.~J.}\ \bibnamefont {Changlani}},\
  }\bibfield  {title} {\bibinfo {title} {Frustration-induced emergent {Hilbert}
  space fragmentation},\ }\href {https://doi.org/10.1103/PhysRevB.103.235133}
  {\bibfield  {journal} {\bibinfo  {journal} {Phys. Rev. B}\ }\textbf {\bibinfo
  {volume} {103}},\ \bibinfo {pages} {235133} (\bibinfo {year}
  {2021})}\BibitemShut {NoStop}%
\bibitem [{\citenamefont {Shastry}\ and\ \citenamefont
  {Sutherland}(1981)}]{Shastry1981}%
  \BibitemOpen
  \bibfield  {author} {\bibinfo {author} {\bibfnamefont {B.~S.}\ \bibnamefont
  {Shastry}}\ and\ \bibinfo {author} {\bibfnamefont {B.}~\bibnamefont
  {Sutherland}},\ }\bibfield  {title} {\bibinfo {title} {Exact ground state of
  a quantum mechanical antiferromagnet},\ }\href@noop {} {\bibfield  {journal}
  {\bibinfo  {journal} {Physica B+C}\ }\textbf {\bibinfo {volume} {108}},\
  \bibinfo {pages} {1069} (\bibinfo {year} {1981})}\BibitemShut {NoStop}%
\bibitem [{\citenamefont {Corboz}\ and\ \citenamefont
  {Mila}(2013)}]{Corboz2013}%
  \BibitemOpen
  \bibfield  {author} {\bibinfo {author} {\bibfnamefont {P.}~\bibnamefont
  {Corboz}}\ and\ \bibinfo {author} {\bibfnamefont {F.}~\bibnamefont {Mila}},\
  }\bibfield  {title} {\bibinfo {title} {Tensor network study of the
  {Shastry-Sutherland} model in zero magnetic field},\ }\href@noop {}
  {\bibfield  {journal} {\bibinfo  {journal} {Phys. Rev. B}\ }\textbf {\bibinfo
  {volume} {87}},\ \bibinfo {pages} {115144} (\bibinfo {year}
  {2013})}\BibitemShut {NoStop}%
\bibitem [{\citenamefont {Kageyama}\ \emph {et~al.}(1999)\citenamefont
  {Kageyama}, \citenamefont {Yoshimura}, \citenamefont {Stern}, \citenamefont
  {Mushnikov}, \citenamefont {Onizuka}, \citenamefont {Kato}, \citenamefont
  {Kosuge}, \citenamefont {Slichter}, \citenamefont {Goto},\ and\ \citenamefont
  {Ueda}}]{Kageyama1999}%
  \BibitemOpen
  \bibfield  {author} {\bibinfo {author} {\bibfnamefont {H.}~\bibnamefont
  {Kageyama}}, \bibinfo {author} {\bibfnamefont {K.}~\bibnamefont {Yoshimura}},
  \bibinfo {author} {\bibfnamefont {R.}~\bibnamefont {Stern}}, \bibinfo
  {author} {\bibfnamefont {N.~V.}\ \bibnamefont {Mushnikov}}, \bibinfo {author}
  {\bibfnamefont {K.}~\bibnamefont {Onizuka}}, \bibinfo {author} {\bibfnamefont
  {M.}~\bibnamefont {Kato}}, \bibinfo {author} {\bibfnamefont {K.}~\bibnamefont
  {Kosuge}}, \bibinfo {author} {\bibfnamefont {C.~P.}\ \bibnamefont
  {Slichter}}, \bibinfo {author} {\bibfnamefont {T.}~\bibnamefont {Goto}},\
  and\ \bibinfo {author} {\bibfnamefont {Y.}~\bibnamefont {Ueda}},\ }\bibfield
  {title} {\bibinfo {title} {Exact dimer ground state and quantized
  magnetization plateaus in the two-dimensional spin system
  {SrCu$_2$(BO$_3$)$_2$}},\ }\href@noop {} {\bibfield  {journal} {\bibinfo
  {journal} {Phys. Rev. Lett.}\ }\textbf {\bibinfo {volume} {82}},\ \bibinfo
  {pages} {3168} (\bibinfo {year} {1999})}\BibitemShut {NoStop}%
\bibitem [{\citenamefont {Miyahara}\ and\ \citenamefont
  {Ueda}(1999)}]{Miyahara1999}%
  \BibitemOpen
  \bibfield  {author} {\bibinfo {author} {\bibfnamefont {S.}~\bibnamefont
  {Miyahara}}\ and\ \bibinfo {author} {\bibfnamefont {K.}~\bibnamefont
  {Ueda}},\ }\bibfield  {title} {\bibinfo {title} {Exact dimer ground state of
  the two dimensional {Heisenberg} spin system {SrCu$_2$(BO$_3$)$_2$}},\
  }\href@noop {} {\bibfield  {journal} {\bibinfo  {journal} {Phys. Rev. Lett.}\
  }\textbf {\bibinfo {volume} {82}},\ \bibinfo {pages} {3701} (\bibinfo {year}
  {1999})}\BibitemShut {NoStop}%
\bibitem [{\citenamefont {Romh\'anyi}\ \emph {et~al.}(2015)\citenamefont
  {Romh\'anyi}, \citenamefont {Penc},\ and\ \citenamefont
  {Ganesh}}]{Romhanyi2015}%
  \BibitemOpen
  \bibfield  {author} {\bibinfo {author} {\bibfnamefont {J.}~\bibnamefont
  {Romh\'anyi}}, \bibinfo {author} {\bibfnamefont {K.}~\bibnamefont {Penc}},\
  and\ \bibinfo {author} {\bibfnamefont {R.}~\bibnamefont {Ganesh}},\
  }\bibfield  {title} {\bibinfo {title} {Hall effect of triplons in a dimerized
  quantum magnet},\ }\href {https://doi.org/10.1038/ncomms7805} {\bibfield
  {journal} {\bibinfo  {journal} {Nat. Commun.}\ }\textbf {\bibinfo {volume}
  {6}},\ \bibinfo {pages} {6805} (\bibinfo {year} {2015})}\BibitemShut
  {NoStop}%
\bibitem [{\citenamefont {Knetter}\ \emph
  {et~al.}(2000{\natexlab{a}})\citenamefont {Knetter}, \citenamefont
  {M{\"u}ller-Hartmann},\ and\ \citenamefont {Uhrig}}]{Knetter2000}%
  \BibitemOpen
  \bibfield  {author} {\bibinfo {author} {\bibfnamefont {C.}~\bibnamefont
  {Knetter}}, \bibinfo {author} {\bibfnamefont {E.}~\bibnamefont
  {M{\"u}ller-Hartmann}},\ and\ \bibinfo {author} {\bibfnamefont {G.~S.}\
  \bibnamefont {Uhrig}},\ }\bibfield  {title} {\bibinfo {title} {Symmetries and
  triplet dispersion in a modified {Shastry-Sutherland} model for
  {SrCu$_2$(BO$_3$)$_2$}},\ }\href
  {https://doi.org/10.1088/0953-8984/12/42/312} {\bibfield  {journal} {\bibinfo
   {journal} {J. Phys.: Condens. Matter}\ }\textbf {\bibinfo {volume} {12}},\
  \bibinfo {pages} {9069} (\bibinfo {year} {2000}{\natexlab{a}})}\BibitemShut
  {NoStop}%
\bibitem [{\citenamefont {Momoi}\ and\ \citenamefont
  {Totsuka}(2000)}]{Momoi2000}%
  \BibitemOpen
  \bibfield  {author} {\bibinfo {author} {\bibfnamefont {T.}~\bibnamefont
  {Momoi}}\ and\ \bibinfo {author} {\bibfnamefont {K.}~\bibnamefont
  {Totsuka}},\ }\bibfield  {title} {\bibinfo {title} {Magnetization plateaus of
  the {Shastry-Sutherland} model for {SrCu$_2$(BO$_3$)$_2$}: Spin-density wave,
  supersolid, and bound states},\ }\href@noop {} {\bibfield  {journal}
  {\bibinfo  {journal} {Phys. Rev. B}\ }\textbf {\bibinfo {volume} {62}},\
  \bibinfo {pages} {15067} (\bibinfo {year} {2000})}\BibitemShut {NoStop}%
\bibitem [{\citenamefont {Totsuka}\ \emph {et~al.}(2001)\citenamefont
  {Totsuka}, \citenamefont {Miyahara},\ and\ \citenamefont
  {Ueda}}]{Totsuka2001}%
  \BibitemOpen
  \bibfield  {author} {\bibinfo {author} {\bibfnamefont {K.}~\bibnamefont
  {Totsuka}}, \bibinfo {author} {\bibfnamefont {S.}~\bibnamefont {Miyahara}},\
  and\ \bibinfo {author} {\bibfnamefont {K.}~\bibnamefont {Ueda}},\ }\bibfield
  {title} {\bibinfo {title} {Low-lying magnetic excitation of the
  {Shastry-Sutherland} model},\ }\href@noop {} {\bibfield  {journal} {\bibinfo
  {journal} {Phys. Rev. Lett.}\ }\textbf {\bibinfo {volume} {86}},\ \bibinfo
  {pages} {520} (\bibinfo {year} {2001})}\BibitemShut {NoStop}%
\bibitem [{\citenamefont {Zayed}\ \emph {et~al.}(2014)\citenamefont {Zayed},
  \citenamefont {R{\"u}egg}, \citenamefont {Str{\"a}ssle}, \citenamefont
  {Stuhr}, \citenamefont {Roessli}, \citenamefont {Ay}, \citenamefont {Mesot},
  \citenamefont {Link}, \citenamefont {Pomjakushina}, \citenamefont
  {Stingaciu}, \citenamefont {Conder},\ and\ \citenamefont
  {R{\o}nnow}}]{Zayed2014}%
  \BibitemOpen
  \bibfield  {author} {\bibinfo {author} {\bibfnamefont {M.~E.}\ \bibnamefont
  {Zayed}}, \bibinfo {author} {\bibfnamefont {C.}~\bibnamefont {R{\"u}egg}},
  \bibinfo {author} {\bibfnamefont {T.}~\bibnamefont {Str{\"a}ssle}}, \bibinfo
  {author} {\bibfnamefont {U.}~\bibnamefont {Stuhr}}, \bibinfo {author}
  {\bibfnamefont {B.}~\bibnamefont {Roessli}}, \bibinfo {author} {\bibfnamefont
  {M.}~\bibnamefont {Ay}}, \bibinfo {author} {\bibfnamefont {J.}~\bibnamefont
  {Mesot}}, \bibinfo {author} {\bibfnamefont {P.}~\bibnamefont {Link}},
  \bibinfo {author} {\bibfnamefont {E.}~\bibnamefont {Pomjakushina}}, \bibinfo
  {author} {\bibfnamefont {M.}~\bibnamefont {Stingaciu}}, \bibinfo {author}
  {\bibfnamefont {K.}~\bibnamefont {Conder}},\ and\ \bibinfo {author}
  {\bibfnamefont {H.~M.}\ \bibnamefont {R{\o}nnow}},\ }\bibfield  {title}
  {\bibinfo {title} {Correlated decay of triplet excitations in the
  {Shastry-Sutherland} compound {SrCu$_2$(BO$_3$)$_2$}},\ }\href
  {https://doi.org/10.1103/PhysRevLett.113.067201} {\bibfield  {journal}
  {\bibinfo  {journal} {Phys. Rev. Lett.}\ }\textbf {\bibinfo {volume} {113}},\
  \bibinfo {pages} {067201} (\bibinfo {year} {2014})}\BibitemShut {NoStop}%
\bibitem [{\citenamefont {Udono}\ and\ \citenamefont {Sato}(2024)}]{Udono2024}%
  \BibitemOpen
  \bibfield  {author} {\bibinfo {author} {\bibfnamefont {M.}~\bibnamefont
  {Udono}}\ and\ \bibinfo {author} {\bibfnamefont {M.}~\bibnamefont {Sato}},\
  }\bibfield  {title} {\bibinfo {title} {Triplons, triplon pairs, and dynamical
  symmetries in laser-driven {Shastry-Sutherland} magnets},\ }\href
  {https://doi.org/10.1103/PhysRevB.110.L201112} {\bibfield  {journal}
  {\bibinfo  {journal} {Phys. Rev. B}\ }\textbf {\bibinfo {volume} {110}},\
  \bibinfo {pages} {L201112} (\bibinfo {year} {2024})}\BibitemShut {NoStop}%
\bibitem [{\citenamefont {Giorgianni}\ \emph {et~al.}(2023)\citenamefont
  {Giorgianni}, \citenamefont {Wehinger}, \citenamefont {Allenspach},
  \citenamefont {Colonna}, \citenamefont {Vicario}, \citenamefont {Puphal},
  \citenamefont {Pomjakushina}, \citenamefont {Normand},\ and\ \citenamefont
  {R{\"u}egg}}]{Giorgianni2023}%
  \BibitemOpen
  \bibfield  {author} {\bibinfo {author} {\bibfnamefont {F.}~\bibnamefont
  {Giorgianni}}, \bibinfo {author} {\bibfnamefont {B.}~\bibnamefont
  {Wehinger}}, \bibinfo {author} {\bibfnamefont {S.}~\bibnamefont
  {Allenspach}}, \bibinfo {author} {\bibfnamefont {N.}~\bibnamefont {Colonna}},
  \bibinfo {author} {\bibfnamefont {C.}~\bibnamefont {Vicario}}, \bibinfo
  {author} {\bibfnamefont {P.}~\bibnamefont {Puphal}}, \bibinfo {author}
  {\bibfnamefont {E.}~\bibnamefont {Pomjakushina}}, \bibinfo {author}
  {\bibfnamefont {B.}~\bibnamefont {Normand}},\ and\ \bibinfo {author}
  {\bibfnamefont {C.}~\bibnamefont {R{\"u}egg}},\ }\bibfield  {title} {\bibinfo
  {title} {Ultrafast frustration breaking and magnetophononic driving of
  singlet excitations in a quantum magnet},\ }\href@noop {} {\bibfield
  {journal} {\bibinfo  {journal} {Phys. Rev. B}\ }\textbf {\bibinfo {volume}
  {107}},\ \bibinfo {pages} {184440} (\bibinfo {year} {2023})}\BibitemShut
  {NoStop}%
\bibitem [{\citenamefont {Eckardt}(2017)}]{Eckardt2017}%
  \BibitemOpen
  \bibfield  {author} {\bibinfo {author} {\bibfnamefont {A.}~\bibnamefont
  {Eckardt}},\ }\bibfield  {title} {\bibinfo {title} {Colloquium: Atomic
  quantum gases in periodically driven optical lattices},\ }\href@noop {}
  {\bibfield  {journal} {\bibinfo  {journal} {Rev. Mod. Phys.}\ }\textbf
  {\bibinfo {volume} {89}},\ \bibinfo {pages} {011004} (\bibinfo {year}
  {2017})}\BibitemShut {NoStop}%
\bibitem [{\citenamefont {D'Alessio}\ and\ \citenamefont
  {Rigol}(2014)}]{DAlessio2014}%
  \BibitemOpen
  \bibfield  {author} {\bibinfo {author} {\bibfnamefont {L.}~\bibnamefont
  {D'Alessio}}\ and\ \bibinfo {author} {\bibfnamefont {M.}~\bibnamefont
  {Rigol}},\ }\bibfield  {title} {\bibinfo {title} {Long-time behavior of
  isolated periodically driven interacting lattice systems},\ }\href
  {https://doi.org/10.1103/PhysRevX.4.041048} {\bibfield  {journal} {\bibinfo
  {journal} {Phys. Rev. X}\ }\textbf {\bibinfo {volume} {4}},\ \bibinfo {pages}
  {041048} (\bibinfo {year} {2014})}\BibitemShut {NoStop}%
\bibitem [{\citenamefont {Lazarides}\ \emph {et~al.}(2014)\citenamefont
  {Lazarides}, \citenamefont {Das},\ and\ \citenamefont
  {Moessner}}]{Lazarides2014}%
  \BibitemOpen
  \bibfield  {author} {\bibinfo {author} {\bibfnamefont {A.}~\bibnamefont
  {Lazarides}}, \bibinfo {author} {\bibfnamefont {A.}~\bibnamefont {Das}},\
  and\ \bibinfo {author} {\bibfnamefont {R.}~\bibnamefont {Moessner}},\
  }\bibfield  {title} {\bibinfo {title} {Equilibrium states of generic quantum
  systems subject to periodic driving},\ }\href
  {https://doi.org/10.1103/PhysRevE.90.012110} {\bibfield  {journal} {\bibinfo
  {journal} {Phys. Rev. E}\ }\textbf {\bibinfo {volume} {90}},\ \bibinfo
  {pages} {012110} (\bibinfo {year} {2014})}\BibitemShut {NoStop}%
\bibitem [{\citenamefont {Knetter}\ \emph
  {et~al.}(2000{\natexlab{b}})\citenamefont {Knetter}, \citenamefont
  {B{\"u}hler}, \citenamefont {M{\"u}ller-Hartmann},\ and\ \citenamefont
  {Uhrig}}]{Knetter2000PRL}%
  \BibitemOpen
  \bibfield  {author} {\bibinfo {author} {\bibfnamefont {C.}~\bibnamefont
  {Knetter}}, \bibinfo {author} {\bibfnamefont {A.}~\bibnamefont {B{\"u}hler}},
  \bibinfo {author} {\bibfnamefont {E.}~\bibnamefont {M{\"u}ller-Hartmann}},\
  and\ \bibinfo {author} {\bibfnamefont {G.~S.}\ \bibnamefont {Uhrig}},\
  }\bibfield  {title} {\bibinfo {title} {Dispersion and symmetry of bound
  states in the {Shastry-Sutherland} model},\ }\href
  {https://doi.org/10.1103/PhysRevLett.85.3958} {\bibfield  {journal} {\bibinfo
   {journal} {Phys. Rev. Lett.}\ }\textbf {\bibinfo {volume} {85}},\ \bibinfo
  {pages} {3958} (\bibinfo {year} {2000}{\natexlab{b}})}\BibitemShut {NoStop}%
\bibitem [{\citenamefont {Mandelstam}\ and\ \citenamefont
  {Tamm}(1945)}]{Mandelstam1945}%
  \BibitemOpen
  \bibfield  {author} {\bibinfo {author} {\bibfnamefont {L.}~\bibnamefont
  {Mandelstam}}\ and\ \bibinfo {author} {\bibfnamefont {I.}~\bibnamefont
  {Tamm}},\ }\bibfield  {title} {\bibinfo {title} {The uncertainty relation
  between energy and time in non-relativistic quantum mechanics},\ }\href@noop
  {} {\bibfield  {journal} {\bibinfo  {journal} {J. Phys. (USSR)}\ }\textbf
  {\bibinfo {volume} {9}},\ \bibinfo {pages} {249} (\bibinfo {year}
  {1945})}\BibitemShut {NoStop}%
\bibitem [{\citenamefont {Deffner}\ and\ \citenamefont
  {Campbell}(2017)}]{Deffner2017}%
  \BibitemOpen
  \bibfield  {author} {\bibinfo {author} {\bibfnamefont {S.}~\bibnamefont
  {Deffner}}\ and\ \bibinfo {author} {\bibfnamefont {S.}~\bibnamefont
  {Campbell}},\ }\bibfield  {title} {\bibinfo {title} {Quantum speed limits:
  from {Heisenberg's} uncertainty principle to optimal quantum control},\
  }\href {https://doi.org/10.1088/1751-8121/aa86c6} {\bibfield  {journal}
  {\bibinfo  {journal} {J. Phys. A: Math. Theor.}\ }\textbf {\bibinfo {volume}
  {50}},\ \bibinfo {pages} {453001} (\bibinfo {year} {2017})}\BibitemShut
  {NoStop}%
\bibitem [{\citenamefont {Clerk}\ \emph {et~al.}(2010)\citenamefont {Clerk},
  \citenamefont {Devoret}, \citenamefont {Girvin}, \citenamefont {Marquardt},\
  and\ \citenamefont {Schoelkopf}}]{Clerk2010}%
  \BibitemOpen
  \bibfield  {author} {\bibinfo {author} {\bibfnamefont {A.~A.}\ \bibnamefont
  {Clerk}}, \bibinfo {author} {\bibfnamefont {M.~H.}\ \bibnamefont {Devoret}},
  \bibinfo {author} {\bibfnamefont {S.~M.}\ \bibnamefont {Girvin}}, \bibinfo
  {author} {\bibfnamefont {F.}~\bibnamefont {Marquardt}},\ and\ \bibinfo
  {author} {\bibfnamefont {R.~J.}\ \bibnamefont {Schoelkopf}},\ }\bibfield
  {title} {\bibinfo {title} {Introduction to quantum noise, measurement, and
  amplification},\ }\href {https://doi.org/10.1103/RevModPhys.82.1155}
  {\bibfield  {journal} {\bibinfo  {journal} {Rev. Mod. Phys.}\ }\textbf
  {\bibinfo {volume} {82}},\ \bibinfo {pages} {1155} (\bibinfo {year}
  {2010})}\BibitemShut {NoStop}%
\bibitem [{\citenamefont {Marcuzzi}\ \emph {et~al.}(2014)\citenamefont
  {Marcuzzi}, \citenamefont {Schick}, \citenamefont {Olmos},\ and\
  \citenamefont {Lesanovsky}}]{Marcuzzi2014}%
  \BibitemOpen
  \bibfield  {author} {\bibinfo {author} {\bibfnamefont {M.}~\bibnamefont
  {Marcuzzi}}, \bibinfo {author} {\bibfnamefont {J.}~\bibnamefont {Schick}},
  \bibinfo {author} {\bibfnamefont {B.}~\bibnamefont {Olmos}},\ and\ \bibinfo
  {author} {\bibfnamefont {I.}~\bibnamefont {Lesanovsky}},\ }\bibfield  {title}
  {\bibinfo {title} {Effective dynamics of strongly dissipative {Rydberg}
  gases},\ }\href {https://doi.org/10.1088/1751-8113/47/48/482001} {\bibfield
  {journal} {\bibinfo  {journal} {J. Phys. A: Math. Theor.}\ }\textbf {\bibinfo
  {volume} {47}},\ \bibinfo {pages} {482001} (\bibinfo {year}
  {2014})}\BibitemShut {NoStop}%
\bibitem [{\citenamefont {Bortz}\ \emph {et~al.}(1975)\citenamefont {Bortz},
  \citenamefont {Kalos},\ and\ \citenamefont {Lebowitz}}]{Bortz1975}%
  \BibitemOpen
  \bibfield  {author} {\bibinfo {author} {\bibfnamefont {A.~B.}\ \bibnamefont
  {Bortz}}, \bibinfo {author} {\bibfnamefont {M.~H.}\ \bibnamefont {Kalos}},\
  and\ \bibinfo {author} {\bibfnamefont {J.~L.}\ \bibnamefont {Lebowitz}},\
  }\bibfield  {title} {\bibinfo {title} {A new algorithm for {Monte Carlo}
  simulation of {Ising} spin systems},\ }\href
  {https://doi.org/10.1016/0021-9991(75)90060-1} {\bibfield  {journal}
  {\bibinfo  {journal} {J. Comput. Phys.}\ }\textbf {\bibinfo {volume} {17}},\
  \bibinfo {pages} {10} (\bibinfo {year} {1975})}\BibitemShut {NoStop}%
\bibitem [{\citenamefont {Gillespie}(1977)}]{Gillespie1977}%
  \BibitemOpen
  \bibfield  {author} {\bibinfo {author} {\bibfnamefont {D.~T.}\ \bibnamefont
  {Gillespie}},\ }\bibfield  {title} {\bibinfo {title} {Exact stochastic
  simulation of coupled chemical reactions},\ }\href
  {https://doi.org/10.1021/j100540a008} {\bibfield  {journal} {\bibinfo
  {journal} {J. Phys. Chem.}\ }\textbf {\bibinfo {volume} {81}},\ \bibinfo
  {pages} {2340} (\bibinfo {year} {1977})}\BibitemShut {NoStop}%
\bibitem [{\citenamefont {Harris}(1974)}]{Harris1974}%
  \BibitemOpen
  \bibfield  {author} {\bibinfo {author} {\bibfnamefont {T.~E.}\ \bibnamefont
  {Harris}},\ }\bibfield  {title} {\bibinfo {title} {Contact interactions on a
  lattice},\ }\href {https://doi.org/10.1214/aop/1176996493} {\bibfield
  {journal} {\bibinfo  {journal} {Ann. Probab.}\ }\textbf {\bibinfo {volume}
  {2}},\ \bibinfo {pages} {969} (\bibinfo {year} {1974})}\BibitemShut {NoStop}%
\bibitem [{\citenamefont {Hinrichsen}(2000)}]{Hinrichsen2000}%
  \BibitemOpen
  \bibfield  {author} {\bibinfo {author} {\bibfnamefont {H.}~\bibnamefont
  {Hinrichsen}},\ }\bibfield  {title} {\bibinfo {title} {Non-equilibrium
  critical phenomena and phase transitions into absorbing states},\ }\href@noop
  {} {\bibfield  {journal} {\bibinfo  {journal} {Adv. Phys.}\ }\textbf
  {\bibinfo {volume} {49}},\ \bibinfo {pages} {815} (\bibinfo {year}
  {2000})}\BibitemShut {NoStop}%
\bibitem [{\citenamefont {Janssen}(1981)}]{Janssen1981}%
  \BibitemOpen
  \bibfield  {author} {\bibinfo {author} {\bibfnamefont {H.~K.}\ \bibnamefont
  {Janssen}},\ }\bibfield  {title} {\bibinfo {title} {On the nonequilibrium
  phase transition in reaction-diffusion systems with an absorbing stationary
  state},\ }\href {https://doi.org/10.1007/BF01319549} {\bibfield  {journal}
  {\bibinfo  {journal} {Z. Phys. B}\ }\textbf {\bibinfo {volume} {42}},\
  \bibinfo {pages} {151} (\bibinfo {year} {1981})}\BibitemShut {NoStop}%
\bibitem [{\citenamefont {Grassberger}(1982)}]{Grassberger1982}%
  \BibitemOpen
  \bibfield  {author} {\bibinfo {author} {\bibfnamefont {P.}~\bibnamefont
  {Grassberger}},\ }\bibfield  {title} {\bibinfo {title} {On phase transitions
  in {Schl\"ogl's} second model},\ }\href {https://doi.org/10.1007/BF01313803}
  {\bibfield  {journal} {\bibinfo  {journal} {Z. Phys. B}\ }\textbf {\bibinfo
  {volume} {47}},\ \bibinfo {pages} {365} (\bibinfo {year} {1982})}\BibitemShut
  {NoStop}%
\bibitem [{\citenamefont {Guti{\'e}rrez}\ \emph {et~al.}(2017)\citenamefont
  {Guti{\'e}rrez}, \citenamefont {Simonelli}, \citenamefont {Archimi},
  \citenamefont {Castellucci}, \citenamefont {Arimondo}, \citenamefont
  {Ciampini}, \citenamefont {Marcuzzi}, \citenamefont {Lesanovsky},\ and\
  \citenamefont {Morsch}}]{Gutierrez2017}%
  \BibitemOpen
  \bibfield  {author} {\bibinfo {author} {\bibfnamefont {R.}~\bibnamefont
  {Guti{\'e}rrez}}, \bibinfo {author} {\bibfnamefont {C.}~\bibnamefont
  {Simonelli}}, \bibinfo {author} {\bibfnamefont {M.}~\bibnamefont {Archimi}},
  \bibinfo {author} {\bibfnamefont {F.}~\bibnamefont {Castellucci}}, \bibinfo
  {author} {\bibfnamefont {E.}~\bibnamefont {Arimondo}}, \bibinfo {author}
  {\bibfnamefont {D.}~\bibnamefont {Ciampini}}, \bibinfo {author}
  {\bibfnamefont {M.}~\bibnamefont {Marcuzzi}}, \bibinfo {author}
  {\bibfnamefont {I.}~\bibnamefont {Lesanovsky}},\ and\ \bibinfo {author}
  {\bibfnamefont {O.}~\bibnamefont {Morsch}},\ }\bibfield  {title} {\bibinfo
  {title} {Experimental signatures of an absorbing-state phase transition in an
  open driven many-body quantum system},\ }\href
  {https://doi.org/10.1103/PhysRevA.96.041602} {\bibfield  {journal} {\bibinfo
  {journal} {Phys. Rev. A}\ }\textbf {\bibinfo {volume} {96}},\ \bibinfo
  {pages} {041602(R)} (\bibinfo {year} {2017})}\BibitemShut {NoStop}%
\bibitem [{\citenamefont {Miyahara}\ and\ \citenamefont
  {Ueda}(2003)}]{Miyahara2003}%
  \BibitemOpen
  \bibfield  {author} {\bibinfo {author} {\bibfnamefont {S.}~\bibnamefont
  {Miyahara}}\ and\ \bibinfo {author} {\bibfnamefont {K.}~\bibnamefont
  {Ueda}},\ }\bibfield  {title} {\bibinfo {title} {Theory of the orthogonal
  dimer {Heisenberg} spin model for {SrCu$_2$(BO$_3$)$_2$}},\ }\href@noop {}
  {\bibfield  {journal} {\bibinfo  {journal} {J. Phys.: Condens. Matter}\
  }\textbf {\bibinfo {volume} {15}},\ \bibinfo {pages} {R327} (\bibinfo {year}
  {2003})}\BibitemShut {NoStop}%
\bibitem [{\citenamefont {Mkhitaryan}\ \emph {et~al.}(2026)\citenamefont
  {Mkhitaryan}, \citenamefont {Kornja{\v{c}}a}, \citenamefont {Lin},
  \citenamefont {Schuckert}, \citenamefont {Hamdan}, \citenamefont {Cant{\'u}},
  \citenamefont {Ali}, \citenamefont {Macr{\`i}}, \citenamefont {Gemelke},
  \citenamefont {Keesling}, \citenamefont {Komar}, \citenamefont {Humble},
  \citenamefont {Bylinski}, \citenamefont {Lopes}, \citenamefont {Liu},
  \citenamefont {Boltasseva}, \citenamefont {Lukin}, \citenamefont {Banerjee},
  \citenamefont {Shalaev},\ and\ \citenamefont {Wang}}]{Mkhitaryan2026}%
  \BibitemOpen
  \bibfield  {author} {\bibinfo {author} {\bibfnamefont {V.}~\bibnamefont
  {Mkhitaryan}}, \bibinfo {author} {\bibfnamefont {M.}~\bibnamefont
  {Kornja{\v{c}}a}}, \bibinfo {author} {\bibfnamefont {M.}~\bibnamefont {Lin}},
  \bibinfo {author} {\bibfnamefont {A.}~\bibnamefont {Schuckert}}, \bibinfo
  {author} {\bibfnamefont {M.}~\bibnamefont {Hamdan}}, \bibinfo {author}
  {\bibfnamefont {S.~H.}\ \bibnamefont {Cant{\'u}}}, \bibinfo {author}
  {\bibfnamefont {A.}~\bibnamefont {Ali}}, \bibinfo {author} {\bibfnamefont
  {T.}~\bibnamefont {Macr{\`i}}}, \bibinfo {author} {\bibfnamefont
  {N.}~\bibnamefont {Gemelke}}, \bibinfo {author} {\bibfnamefont
  {A.}~\bibnamefont {Keesling}}, \bibinfo {author} {\bibfnamefont
  {P.}~\bibnamefont {Komar}}, \bibinfo {author} {\bibfnamefont {T.~S.}\
  \bibnamefont {Humble}}, \bibinfo {author} {\bibfnamefont {A.}~\bibnamefont
  {Bylinski}}, \bibinfo {author} {\bibfnamefont {P.~L.~S.}\ \bibnamefont
  {Lopes}}, \bibinfo {author} {\bibfnamefont {F.}~\bibnamefont {Liu}}, \bibinfo
  {author} {\bibfnamefont {A.}~\bibnamefont {Boltasseva}}, \bibinfo {author}
  {\bibfnamefont {M.~D.}\ \bibnamefont {Lukin}}, \bibinfo {author}
  {\bibfnamefont {A.}~\bibnamefont {Banerjee}}, \bibinfo {author}
  {\bibfnamefont {V.~M.}\ \bibnamefont {Shalaev}},\ and\ \bibinfo {author}
  {\bibfnamefont {S.-T.}\ \bibnamefont {Wang}},\ }\href@noop {} {\bibinfo
  {title} {Analog quantum simulation of {Shastry-Sutherland} {Ising}
  materials}} (\bibinfo {year} {2026}),\ \Eprint
  {https://arxiv.org/abs/2610.12800} {arXiv:2610.12800} \BibitemShut {NoStop}%
\bibitem [{\citenamefont {Spar}\ \emph {et~al.}(2022)\citenamefont {Spar},
  \citenamefont {Guardado-Sanchez}, \citenamefont {Chi}, \citenamefont {Yan},\
  and\ \citenamefont {Bakr}}]{Spar2022}%
  \BibitemOpen
  \bibfield  {author} {\bibinfo {author} {\bibfnamefont {B.~M.}\ \bibnamefont
  {Spar}}, \bibinfo {author} {\bibfnamefont {E.}~\bibnamefont
  {Guardado-Sanchez}}, \bibinfo {author} {\bibfnamefont {S.}~\bibnamefont
  {Chi}}, \bibinfo {author} {\bibfnamefont {Z.~Z.}\ \bibnamefont {Yan}},\ and\
  \bibinfo {author} {\bibfnamefont {W.~S.}\ \bibnamefont {Bakr}},\ }\bibfield
  {title} {\bibinfo {title} {Realization of a {Fermi-Hubbard} optical tweezer
  array},\ }\href@noop {} {\bibfield  {journal} {\bibinfo  {journal} {Phys.
  Rev. Lett.}\ }\textbf {\bibinfo {volume} {128}},\ \bibinfo {pages} {223202}
  (\bibinfo {year} {2022})}\BibitemShut {NoStop}%
\bibitem [{\citenamefont {Yan}\ \emph {et~al.}(2022)\citenamefont {Yan},
  \citenamefont {Spar}, \citenamefont {Prichard}, \citenamefont {Chi},
  \citenamefont {Wei}, \citenamefont {Ibarra-Garc{\'i}a-Padilla}, \citenamefont
  {Hazzard},\ and\ \citenamefont {Bakr}}]{Yan2022}%
  \BibitemOpen
  \bibfield  {author} {\bibinfo {author} {\bibfnamefont {Z.~Z.}\ \bibnamefont
  {Yan}}, \bibinfo {author} {\bibfnamefont {B.~M.}\ \bibnamefont {Spar}},
  \bibinfo {author} {\bibfnamefont {M.~L.}\ \bibnamefont {Prichard}}, \bibinfo
  {author} {\bibfnamefont {S.}~\bibnamefont {Chi}}, \bibinfo {author}
  {\bibfnamefont {H.-T.}\ \bibnamefont {Wei}}, \bibinfo {author} {\bibfnamefont
  {E.}~\bibnamefont {Ibarra-Garc{\'i}a-Padilla}}, \bibinfo {author}
  {\bibfnamefont {K.~R.~A.}\ \bibnamefont {Hazzard}},\ and\ \bibinfo {author}
  {\bibfnamefont {W.~S.}\ \bibnamefont {Bakr}},\ }\bibfield  {title} {\bibinfo
  {title} {Two-dimensional programmable tweezer arrays of fermions},\
  }\href@noop {} {\bibfield  {journal} {\bibinfo  {journal} {Phys. Rev. Lett.}\
  }\textbf {\bibinfo {volume} {129}},\ \bibinfo {pages} {123201} (\bibinfo
  {year} {2022})}\BibitemShut {NoStop}%
\bibitem [{\citenamefont {Koga}\ \emph {et~al.}(2000)\citenamefont {Koga},
  \citenamefont {Okunishi},\ and\ \citenamefont {Kawakami}}]{Koga2000}%
  \BibitemOpen
  \bibfield  {author} {\bibinfo {author} {\bibfnamefont {A.}~\bibnamefont
  {Koga}}, \bibinfo {author} {\bibfnamefont {K.}~\bibnamefont {Okunishi}},\
  and\ \bibinfo {author} {\bibfnamefont {N.}~\bibnamefont {Kawakami}},\
  }\bibfield  {title} {\bibinfo {title} {First-order quantum phase transition
  in the orthogonal-dimer spin chain},\ }\href
  {https://doi.org/10.1103/PhysRevB.62.5558} {\bibfield  {journal} {\bibinfo
  {journal} {Phys. Rev. B}\ }\textbf {\bibinfo {volume} {62}},\ \bibinfo
  {pages} {5558} (\bibinfo {year} {2000})}\BibitemShut {NoStop}%
\bibitem [{\citenamefont {Ghosh}\ \emph {et~al.}(2022)\citenamefont {Ghosh},
  \citenamefont {M{\"u}ller},\ and\ \citenamefont {Thomale}}]{Ghosh2022}%
  \BibitemOpen
  \bibfield  {author} {\bibinfo {author} {\bibfnamefont {P.}~\bibnamefont
  {Ghosh}}, \bibinfo {author} {\bibfnamefont {T.}~\bibnamefont {M{\"u}ller}},\
  and\ \bibinfo {author} {\bibfnamefont {R.}~\bibnamefont {Thomale}},\
  }\bibfield  {title} {\bibinfo {title} {Another exact ground state of a
  two-dimensional quantum antiferromagnet},\ }\href
  {https://doi.org/10.1103/PhysRevB.105.L180412} {\bibfield  {journal}
  {\bibinfo  {journal} {Phys. Rev. B}\ }\textbf {\bibinfo {volume} {105}},\
  \bibinfo {pages} {L180412} (\bibinfo {year} {2022})}\BibitemShut {NoStop}%
\bibitem [{\citenamefont {Ghosh}\ \emph {et~al.}(2023)\citenamefont {Ghosh},
  \citenamefont {Seufert}, \citenamefont {M{\"u}ller}, \citenamefont {Mila},\
  and\ \citenamefont {Thomale}}]{Ghosh2023}%
  \BibitemOpen
  \bibfield  {author} {\bibinfo {author} {\bibfnamefont {P.}~\bibnamefont
  {Ghosh}}, \bibinfo {author} {\bibfnamefont {J.}~\bibnamefont {Seufert}},
  \bibinfo {author} {\bibfnamefont {T.}~\bibnamefont {M{\"u}ller}}, \bibinfo
  {author} {\bibfnamefont {F.}~\bibnamefont {Mila}},\ and\ \bibinfo {author}
  {\bibfnamefont {R.}~\bibnamefont {Thomale}},\ }\bibfield  {title} {\bibinfo
  {title} {Maple leaf antiferromagnet in a magnetic field},\ }\href
  {https://doi.org/10.1103/PhysRevB.108.L060406} {\bibfield  {journal}
  {\bibinfo  {journal} {Phys. Rev. B}\ }\textbf {\bibinfo {volume} {108}},\
  \bibinfo {pages} {L060406} (\bibinfo {year} {2023})}\BibitemShut {NoStop}%
\bibitem [{\citenamefont {Bon{\v c}a}\ \emph {et~al.}(2007)\citenamefont
  {Bon{\v c}a}, \citenamefont {Maekawa},\ and\ \citenamefont
  {Tohyama}}]{Bonca2007}%
  \BibitemOpen
  \bibfield  {author} {\bibinfo {author} {\bibfnamefont {J.}~\bibnamefont
  {Bon{\v c}a}}, \bibinfo {author} {\bibfnamefont {S.}~\bibnamefont
  {Maekawa}},\ and\ \bibinfo {author} {\bibfnamefont {T.}~\bibnamefont
  {Tohyama}},\ }\bibfield  {title} {\bibinfo {title} {Numerical approach to
  low-doping regime of the $t$-${J}$ model},\ }\href
  {https://doi.org/10.1103/PhysRevB.76.035121} {\bibfield  {journal} {\bibinfo
  {journal} {Phys. Rev. B}\ }\textbf {\bibinfo {volume} {76}},\ \bibinfo
  {pages} {035121} (\bibinfo {year} {2007})}\BibitemShut {NoStop}%
\bibitem [{\citenamefont {Wang}\ and\ \citenamefont
  {Batista}(2018)}]{Wang2018}%
  \BibitemOpen
  \bibfield  {author} {\bibinfo {author} {\bibfnamefont {Z.}~\bibnamefont
  {Wang}}\ and\ \bibinfo {author} {\bibfnamefont {C.~D.}\ \bibnamefont
  {Batista}},\ }\bibfield  {title} {\bibinfo {title} {Dynamics and
  instabilities of the {Shastry-Sutherland} model},\ }\href
  {https://doi.org/10.1103/PhysRevLett.120.247201} {\bibfield  {journal}
  {\bibinfo  {journal} {Phys. Rev. Lett.}\ }\textbf {\bibinfo {volume} {120}},\
  \bibinfo {pages} {247201} (\bibinfo {year} {2018})}\BibitemShut {NoStop}%
\bibitem [{\citenamefont {Kubo}(1954)}]{Kubo1954}%
  \BibitemOpen
  \bibfield  {author} {\bibinfo {author} {\bibfnamefont {R.}~\bibnamefont
  {Kubo}},\ }\bibfield  {title} {\bibinfo {title} {Note on the stochastic
  theory of resonance absorption},\ }\href {https://doi.org/10.1143/JPSJ.9.935}
  {\bibfield  {journal} {\bibinfo  {journal} {J. Phys. Soc. Jpn.}\ }\textbf
  {\bibinfo {volume} {9}},\ \bibinfo {pages} {935} (\bibinfo {year}
  {1954})}\BibitemShut {NoStop}%
\bibitem [{\citenamefont {L{\"u}beck}(2004)}]{Lubeck2004}%
  \BibitemOpen
  \bibfield  {author} {\bibinfo {author} {\bibfnamefont {S.}~\bibnamefont
  {L{\"u}beck}},\ }\bibfield  {title} {\bibinfo {title} {Universal scaling
  behavior of non-equilibrium phase transitions},\ }\href@noop {} {\bibfield
  {journal} {\bibinfo  {journal} {Int. J. Mod. Phys. B}\ }\textbf {\bibinfo
  {volume} {18}},\ \bibinfo {pages} {3977} (\bibinfo {year}
  {2004})}\BibitemShut {NoStop}%
\bibitem [{\citenamefont {Sakurai}\ and\ \citenamefont
  {Napolitano}(2020)}]{Sakurai2020}%
  \BibitemOpen
  \bibfield  {author} {\bibinfo {author} {\bibfnamefont {J.~J.}\ \bibnamefont
  {Sakurai}}\ and\ \bibinfo {author} {\bibfnamefont {J.}~\bibnamefont
  {Napolitano}},\ }\href@noop {} {\emph {\bibinfo {title} {Modern Quantum
  Mechanics}}},\ \bibinfo {edition} {3rd}\ ed.\ (\bibinfo  {publisher}
  {Cambridge University Press},\ \bibinfo {address} {Cambridge},\ \bibinfo
  {year} {2020})\BibitemShut {NoStop}%
\end{thebibliography}%

\end{document}